\documentclass[aps,prd,twocolumn,superscriptaddress,nofootinbib,floatfix]{revtex4-2}
\usepackage{booktabs,graphicx,amsmath,amssymb,bm}
\usepackage[colorlinks=true,linkcolor=blue,citecolor=blue,urlcolor=blue]{hyperref}
\newcommand{\pd}[2]{\frac{\partial #1}{\partial #2}}
\newcommand{\mean}[1]{\langle #1\rangle}
\newcommand{\Cs}{c_\sigma^2}\newcommand{\Cw}{c_\omega^2}\newcommand{\Cr}{c_\rho^2}
\newcommand{\Msun}{M_\odot}
\newcommand{\fmu}{\mathrm{fm}}
\newcommand{\Lv}{\Lambda_v}\newcommand{\Ls}{\Lambda_s}
\newcommand{\gs}{g_\sigma\sigma}\newcommand{\gw}{g_\omega\omega_0}\newcommand{\gr}{g_\rho\rho_3^0}
\newcommand{\cA}{\mathcal A}\newcommand{\cB}{\mathcal B}\newcommand{\cC}{\mathcal C}
\newcommand{\Xw}{X_\omega}\newcommand{\Xr}{X_\rho}\newcommand{\ms}{{m_{*}}}\newcommand{\ctw}{\tilde c_\omega^2}\newcommand{\ctr}{\tilde c_\rho^2}

\usepackage[normalem]{ulem}  

\begin{document}

\title{Relativistic entrainment in superfluid neutron star cores: an extensive nonlinear mean-field treatment}

\author{Apurba Kheto}
\affiliation{Government General Degree College, Singur, Jalaghata, Hooghly, West Bengal - 712409, India}
\author{Prasanta Char}
\email{Contact author: prasanta.char@usal.es}
\affiliation{Departamento de F\'isica Fundamental and IUFFyM, Universidad de Salamanca, Plaza de la Merced S/N, E-37008 Salamanca, Spain}
\affiliation{Space Sciences, Technologies and Astrophysics Research (STAR) Institute, Universit\'e de Li\`ege, B\^at. B5a, 4000 Li\`ege, Belgium}

\begin{abstract}
We investigate the entrainment effect between two fluids in the neutron star core. One is the neutron superfluid and the other is a charge-neutral fluid composed of protons and leptons. We use relativistic mean-field models with an $\omega$ self-coupling, along with $\omega$--$\rho$ and $\sigma$--$\rho$ couplings, to describe the matter. These models satisfy the maximum mass constraints from pulsar observations and experimental constraints on the nuclear symmetry energy. In our calculations, the nonlinear coupling terms contribute only to static screening of the vector couplings. We describe the moving Fermi seas of the nucleons by Lorentz boosts rather than by displaced spheres. We then isolate the effects of the slope $L$ of the symmetry energy with families of models that share the same symmetry energy at $n_b\simeq0.1\,\fmu^{-3}$, and find that $L$ changes the entrainment by about $25\%$ near saturation. An exact relation ties a star's entrainment profile to its proton density and to how close the matter is to the two-fluid stability limit. At identical input, the coefficient of the entrainment matrix  calculated from the master function  then differs from the relativistic Landau-liquid formula only in the way the leptons are assigned. 

\end{abstract}

\maketitle

\section{Introduction}\label{sec:intro}
After the violent birth from a core-collapse supernova explosion, a proto-neutron star undergoes several stages of cooling over the next few years and becomes a cold neutron star in $\beta$-equilibrium \cite{Gnedin:2000me}. When its internal temperature falls below a critical temperature ($\sim 10^9$ K), the nucleons may form Cooper pairs, giving rise to a superfluid interior \cite{Migdal:1959noc,Dean:2002zx}, containing several fluid components such as, the superfluid neutrons and a charge neutral fluid combination of proton and leptons, for a nucleonic star. The two fluids can then move with different velocities, but the strong interaction couples their momenta: a neutron quasiparticle drags a cloud of protons with it. This is the Andreev-Bashkin effect, or entrainment \cite{Andreev:1976}. It enters the dynamics of pulsar glitches through crustal superfluidity \cite{Baym:1969fiw, Anderson:1975zze,Chamel:2012ae}, the frequencies of superfluid oscillation modes \cite{Comer:1999rs,Andersson:2002jd,Lin:2007dg}. Superfluidity can also affect the cooling of newly born stars \cite{Page:2010aw, Shternin:2010qi}. Bragg scattering in the inner crust produces a strong entrainment that limits the angular momentum the crustal superfluid can store \cite{Andersson:2012iu,Chamel:2012ae}, which has turned attention to the core. 
Detailed studies of superfluidity in neutron stars can be found in literature, both in Newtonian and general relativistic formalism \cite{Prix:2001xc,Andersson:2020phh, Chamel:2008ut, Haskell:2017lkl}. In particular, the two-fluid formalism has been used extensively to study the macroscopic structure of superfluid neutron stars \cite{Carter:1987qr, Comer:1994tw, Carter:1995if,Carter:1998rn, Langlois:1997bz}. Two-fluid formalism has been extended to study slowly rotating superfluid neutron stars \cite{Andersson:2000hy,Comer:2004yj,Kheto:2015gha,Aranguren:2022ted}. In recent times, the effects of superfluidity has also been investigated in the context of tidal deformability, I-Love-Q relations of neutron stars \cite{Char:2018grw,Datta:2019ueq, Yeung:2021wvt,Aranguren:2023ujo,Carlier:2026qfy}.

Core entrainment has been computed in two ways. In Fermi-liquid theory, the entrainment matrix follows from the Landau parameters \cite{Borumand:1996zz,Chamel:2006rc,Chamel:2019uxa,Allard:2020gvh}. Its relativistic form was given by Gusakov and collaborators \cite{Gusakov:2005jx,Gusakov:2009kc}. In the field-theoretic approach, the master function of the two-fluid formalism is built from a relativistic mean-field (RMF) Lagrangian \cite{Boguta:1977xi,Serot:1984ey}. First, \citet{Comer:2002dm} did this for the $\sigma$--$\omega$ model. Then, \citet{Kheto:2013kfa} added the $\rho$ meson and scalar self-interactions. Later, \citet{Sourie:2016hrk} noted that these papers describe the moving proton fluid by a displaced Fermi sphere, which misses the Lorentz deformation of the sea at second order in the velocity. With Lorentz-boosted seas and density-dependent couplings they obtained an entrainment matrix that fulfils the sum rules for any relative velocity and agrees with Fermi-liquid theory at small velocity, which the matrix of the earlier papers does not.

The models of those calculations predate several constraints: pulsars of about $2\,\Msun$ \cite{Antoniadis:2013pzd,NANOGrav:2019jur,Fonseca:2021wxt}, the NICER radii \cite{Riley:2019yda,Riley:2021pdl,Miller:2019cac,Miller:2021qha}, and the PREX and CREX results on the symmetry energy \cite{PREX:2021umo,Reed:2021nqk,CREX:2022kgg}. The standard RMF models can be extended to contain an $\omega$ self-coupling $\zeta$ \cite{Mueller:1996pm}, which softens the equation of state at high density, and $\omega-\rho$ and $\sigma-\rho$ couplings $\Lv$ and $\Ls$ \cite{Horowitz:2000xj}, respectively, which lower the slope $L$ of the symmetry energy. Some recent example models of this type are BigApple \cite{Fattoyev:2020cws}, FSU2H and FSU2R \cite{Tolos:2016hhl,Tolos:2017lgv} have  $L=40$, $45$ and $47$\,MeV. The older GL and NL3 models from earlier works \cite{Kheto:2013kfa, Kheto:2015gha} have $L=95$ and $118$\,MeV.

In this work, we generalize the entrainment calculation of \cite{Kheto:2013kfa} to Lagrangians with nonlinear couplings ($\zeta$, $\Lv$, and $\Ls$) linking the $\omega$, $\rho$, and scalar meson fields, retaining the frame, mean-field equations, stress-tensor formalism \cite{Comer:2002dm,Kheto:2013kfa}, and slow-rotation expansion while using boosted Fermi seas. Separating isoscalar and isovector contributions, we compare the boosted description step by step with the displaced-sphere method across eleven parameter sets—five supporting $2\,\Msun$—and three model families sharing a common subsaturation symmetry energy at different $L$; each star's crust is computed from the same Lagrangian and matched to the core via a Maxwell construction. We address three questions: How do the nonlinear terms enter the entrainment coefficients? How strongly does $L$ affect entrainment at that fixed symmetry energy? What distinguishes the field-theoretic (master-function) and Landau-liquid results at identical inputs? Finally, we show why the boosted sea is the physical description of a moving Fermi sea (Sec.~\ref{sec:why}), trace how the velocity-squared terms in earlier closed forms arise and vanish (Sec.~\ref{sec:disp}), and correct a sign error in the exchange term of the numerical results for the $\rho$-meson models in \cite{Kheto:2013kfa}, whose analytic expressions remain valid (Sec.~\ref{sec:kb14}).

The paper is organized as follows. We describe the formalism in Sec.~\ref{sec:model}, the parameter sets in Sec.~\ref{sec:sets}, and the results and discussion in Sec.~\ref{sec:res}. Section~\ref{sec:comp} compares our findings with earlier work, and Sec.~\ref{sec:sum} gives the summary and conclusions. We use units $\hbar=c=1$ and the signature $(-,+,+,+)$.

\section{Formalism}\label{sec:model}
In the following, we provide a pedagogical review of the two-fluid description of neutron star matter within the RMF theory. Following earlier works, we consider the neutron fluid as superfluid, and the charge neutral combination of proton and leptons as normal fluid which we label as ``proton fluid" for simplicity.

\subsection{Two-fluid formalism}\label{sec:ent}

The master function $\Lambda(n^2,p^2,x^2)$ of the two-fluid formalism as described in Refs. \cite{Carter:1987qr,Comer:1994tw,Carter:1995if,Comer:1999rs,Andersson:2006nr} depends on the scalars: $n^2=-n_\mu n^\mu$, $p^2=-p_\mu p^\mu$ and $x^2=-n_\mu p^\mu$ of the neutron and proton currents. For parallel currents, $-\Lambda$ represents the total thermodynamic energy density. The stress tensor is,
\begin{equation}
T^\mu{}_\nu=\Psi\,\delta^\mu{}_\nu+n^\mu\mu_\nu+p^\mu\chi_\nu,\qquad \Psi=\Lambda-n^\rho\mu_\rho-p^\rho\chi_\rho ,\label{eq:Tmn}
\end{equation}
with the momentum covectors
\begin{equation}
\mu_\nu=\cB n_\nu+\cA p_\nu,\qquad \chi_\nu=\cA n_\nu+\cC p_\nu ,\label{eq:munu}
\end{equation}
whose magnitudes are the chemical potentials of the neutron fluid and of the charge-neutral proton fluid (protons and leptons). The coefficients are
\begin{equation}
\cA=-\pd{\Lambda}{x^2},\qquad \cB=-2\pd{\Lambda}{n^2},\qquad \cC=-2\pd{\Lambda}{p^2},\label{eq:ABCdef}
\end{equation}
and entrainment vanishes for $\cA=0$. \citet{Comer:2002dm} showed how to obtain $\Lambda$ and the coefficients from the averaged stress tensor of a microscopic model [their Eqs.~(42)--(44)],
\begin{align}
\cA&=-\frac{n_\mu p_\nu\mean{T^{\mu\nu}}+x^2\Lambda}{x^4-n^2p^2},\qquad \cB=\frac{p_\mu p_\nu\mean{T^{\mu\nu}}+p^2\Lambda}{x^4-n^2p^2},\nonumber\\
\cC&=\frac{n_\mu n_\nu\mean{T^{\mu\nu}}+n^2\Lambda}{x^4-n^2p^2},\label{eq:ABCT}
\end{align}
and, for currents along $z$,
\begin{equation}
\Lambda=\mean{T^0{}_0}+\mean{T^z{}_z}-\mean{T^x{}_x}.\label{eq:Lam47}
\end{equation}
Equations~\eqref{eq:ABCT} and \eqref{eq:Lam47} follow from Eq.~\eqref{eq:Tmn}. For a microscopic model they are consistent only if $\mean{T^{\mu\nu}}$ has the two-fluid form, and in the mean-field model this depends on how the moving Fermi seas are described (Sec.~\ref{sec:T}). For slow relative motion one expands $\Lambda$ in $x^2-np$ [Eq.~(61) of Ref.~\cite{Comer:2002dm}], and on the background $x^2=np$ only the first two terms are needed.

\subsection{Relativistic mean-field model}\label{sec:rmf}

The Lagrangian density for the nucleon-nucleon interaction through the scalar $\sigma$, an isoscalar vector $\omega_\mu$ and an isovector vector $\bm\rho_\mu$ mesons is given by \cite{Horowitz:2000xj},

\begin{widetext}
\begin{align}
\mathcal L=&\sum_B\bar\psi_B\big(i\gamma^\mu\partial_\mu-m+g_\sigma\sigma-g_\omega\gamma^\mu\omega_\mu-g_\rho\gamma^\mu\bm t_B\!\cdot\!\bm\rho_\mu\big)\psi_B
-\tfrac12\big(\partial_\mu\sigma\partial^\mu\sigma+m_\sigma^2\sigma^2\big)-U(\sigma)\nonumber\\
&-\tfrac14\omega_{\mu\nu}\omega^{\mu\nu}-\tfrac12m_\omega^2\omega_\mu\omega^\mu+\frac{\zeta}{24}\big(g_\omega^2\omega_\mu\omega^\mu\big)^2
-\tfrac14\bm\rho_{\mu\nu}\!\cdot\!\bm\rho^{\mu\nu}-\tfrac12m_\rho^2\bm\rho_\mu\!\cdot\!\bm\rho^\mu\nonumber\\
&+\Lv\big(g_\omega^2\omega_\mu\omega^\mu\big)\big(g_\rho^2\bm\rho_\nu\!\cdot\!\bm\rho^\nu\big)-\Ls\big(g_\sigma^2\sigma^2\big)\big(g_\rho^2\bm\rho_\nu\!\cdot\!\bm\rho^\nu\big),\label{eq:L}
\end{align}
\end{widetext}

with $U(\sigma)=\tfrac13bm(g_\sigma\sigma)^3+\tfrac14c(g_\sigma\sigma)^4$, the nucleon mass $m$, $\Cs=(g_\sigma/m_\sigma)^2$, $\Cw=(g_\omega/m_\omega)^2$ and $\Cr=(g_\rho/m_\rho)^2$. For $\zeta=\Lv=\Ls=0$, it becomes the Lagrangian of \citet{Kheto:2013kfa}, and without the $\rho$ meson and $U$, it is of \citet{Comer:2002dm} . In the mean-field approximation we write $\gs=m-\ms$ for the scalar field, $\gw$ and $\gr$ for the time components of the vector fields, and $\phi_\omega=g_\omega\omega^z$ and $\phi_\rho=g_\rho\rho_3^z$ for their $z$ components, as in Ref.~\cite{Kheto:2013kfa}. The vector fields enter only through the invariants
\begin{equation}
\Xw=(\gw)^2-\phi_\omega^2,\qquad \Xr=(\gr)^2-\phi_\rho^2 ,\label{eq:XY}
\end{equation}
and the meson part of Eq.~\eqref{eq:L} is
\begin{align}
\mathcal L_m=&\frac{\Xw }{2\Cw}+\frac{\zeta}{24}\Xw ^2+\frac{\Xr }{2\Cr}+\Lv\Xw\Xr\nonumber\\
&+\Ls(\gs)^2\Xr -\frac{(\gs)^2}{2\Cs}-U(\sigma).\label{eq:Lm}
\end{align}

The field equations are
\begin{align}
\ms&=m-\Cs\mean{\bar\psi\psi}+bm\Cs(m-\ms)^2\nonumber\\
&\quad+c\,\Cs(m-\ms)^3-2\Ls\Cs(m-\ms)\,\Xr ,\label{eq:gapK}\\
a_\omega\,g_\omega\omega^\mu&=-\Cw\,(n^\mu+p^\mu),\label{eq:omega}\\
a_\rho\,g_\rho\rho_3^\mu&=-\tfrac12\Cr\,(p^\mu-n^\mu),\label{eq:rho}
\end{align}
with $\mean{\bar\psi\psi}$ the scalar density, $a_\omega=1+\tfrac{\zeta}{6}\Cw \Xw +2\Lv\Cw \Xr $ and $a_\rho=1+2\Lv\Cr \Xw +2\Ls\Cr(m-\ms)^2$. Because the nonlinear terms depend on $\Xw $ and $\Xr $ only, every component of $g_\omega\omega^\mu$ carries the same factor $a_\omega$ and every component of $g_\rho\rho_3^\mu$ the same $a_\rho$. The time components generalise Eqs.~(15)--(19) of \cite{Kheto:2013kfa}; the $z$ components are their equations for $\phi_\omega=g_\omega\omega^z$ and $\phi_\rho=g_\rho\rho_3^z$. A nucleon of canonical momentum $k^\mu$ has the kinetic momentum $\pi^\mu=k^\mu-V^\mu_B$, $\pi_\mu\pi^\mu=-m_*^2$, with the potentials
\begin{equation}
V_n^\mu=-g_\omega\omega^\mu+\tfrac12g_\rho\rho_3^\mu,\qquad V_p^\mu=-g_\omega\omega^\mu-\tfrac12g_\rho\rho_3^\mu .\label{eq:V}
\end{equation}
We define the screened couplings
\begin{equation}
\ctw=\frac{\Cw}{a_\omega},\qquad \ctr=\frac{\Cr}{a_\rho},\label{eq:screen}
\end{equation}
so that $g_\omega\omega^\mu=-\ctw(n^\mu+p^\mu)$ and $g_\rho\rho_3^\mu=-\tfrac12\ctr(p^\mu-n^\mu)$. For $\zeta=\Lv=\Ls=0$, $\ctw=\Cw$ and $\ctr=\Cr$.

\subsection{The frame and the moving Fermi seas}\label{sec:seas}
In earlier works, a particular frame has been adopted in which the neutrons have zero spatial momentum and the protons carry the wave vector $(k^0,0,0,K)$ \cite{Comer:2002dm,Kheto:2013kfa}. In the two-fluid formalism, $\mu_\nu$ and $\chi_\nu$ are the canonical momenta per particle, which  are the gradients of the condensate phases in the superfluid. With $\chi^N_\nu$ the proton part of $\chi_\nu$, the frame is
\begin{equation}
\mu_z=0,\qquad \chi^N_z=K .\label{eq:frame}
\end{equation}

A degenerate Fermi sea in equilibrium is isotropic in the rest frame of its fluid. Let fluid $B$ have the rest-frame Fermi momentum $k_B$, the rest density $n_B=k_B^3/3\pi^2$ and the four-velocity $u_B^\mu=\gamma_B(1,0,0,v_B)$. Its occupation number is the scalar
\begin{equation}
f_B(\pi)=\theta\big(x_B+\pi_\mu u_B^\mu\big),\qquad x_B=\sqrt{k_B^2+m_*^2} .\label{eq:fboost}
\end{equation}
Since $f_B$ and the measure $d^3\pi/\pi^0$ are invariant, the averages over the sea are tensors built from $u_B^\mu$ and $g^{\mu\nu}$ [cf.\ Eqs.~(61)--(65) of Ref.~\cite{Sourie:2016hrk}], and their coefficients are the rest-frame values (Appendix~\ref{app:boost}):
\begin{align}
\mean{\bar\psi_B\psi_B}&=\rho_s(k_B,\ms),\qquad \mean{\bar\psi_B\gamma^\mu\psi_B}=n_Bu_B^\mu,\label{eq:curr}\\
\mean{\bar\psi_B\gamma^\mu\pi^\nu\psi_B}&=(\varepsilon_B+P_B)\,u_B^\mu u_B^\nu+P_B\,g^{\mu\nu}.\label{eq:Tkin}
\end{align}
Here $\rho_s$, $\varepsilon_B$ and $P_B$ are the scalar density, energy density and pressure of a free Fermi gas of mass $\ms$ and Fermi momentum $k_B$, and $\varepsilon_B+P_B=x_Bn_B$. These closed forms replace the cylindrical integrals over displaced spheres, Eqs.~(24), (25) and (27) of \cite{Kheto:2013kfa}.

The canonical momentum per particle at the Fermi surface is $x_Bu_{B\nu}$ plus the vector potential, and the leptons, which neutralise the protons and move with them, add $\mu_eu_{p\nu}$ to $\chi_\nu$:
\begin{equation}
\mu_\nu=x_nu_{n\nu}+V_{n\nu},\qquad \chi_\nu=\underbrace{x_pu_{p\nu}+V_{p\nu}}_{\chi^N_\nu}+\mu_eu_{p\nu}.\label{eq:muboost}
\end{equation}
The frame conditions~\eqref{eq:frame} fix the velocities,
\begin{equation}
x_n\gamma_nv_n+V_n^z=0,\qquad x_p\gamma_pv_p+V_p^z=K .\label{eq:vel}
\end{equation}
The currents are $n^\mu=n_nu_n^\mu$ and $p^\mu=n_pu_p^\mu$, so the rest densities are the variables of $\Lambda$: $n^2=n_n^2$, $p^2=n_p^2$, and $x^2=n_nn_p\Gamma$ with the relative Lorentz factor $\Gamma=-u_n\!\cdot\!u_p$. We write $\Delta=(v_p-v_n)/(1-v_nv_p)$ for the relative speed. The scalar density does not depend on the velocities. Equations~\eqref{eq:gapK}--\eqref{eq:rho} and \eqref{eq:vel} are seven algebraic equations for $\ms$, $\gw$, $\phi_\omega$, $\gr$, $\phi_\rho$, $v_n$ and $v_p$ at given $(k_n,k_p,K)$.

\subsection{Why boosted rather than displaced seas}\label{sec:why}

Three physical arguments favour the boosted sea over the displaced sphere.

\textit{Equilibrium.} At zero temperature a Fermi gas with given momentum and particle number is in its state of lowest energy. With Lagrange multipliers $\lambda$ for the number and $v$ for the momentum, the occupation that minimises $\sum(E_\pi-v\pi_z)$ is
\begin{equation}
f(\pi)=\theta\big(\lambda-E_\pi+v\pi_z\big),\qquad E_\pi=\sqrt{\pi^2+m_*^2} ,\label{eq:fmin}
\end{equation}
which is Eq.~\eqref{eq:fboost} with $v=v_B$ and $\lambda=x_B/\gamma_B$. The boosted sea is thus the equilibrium state of a fluid moving with velocity $v_B$. The displaced sphere $\theta(k_B-|\bm\pi-\sigma_B\hat z|)$ is not of this form and is not a stationary point of the energy at fixed momentum. Its energy exceeds that of the boosted sea with the same lab-frame density and momentum, by an amount of fourth order in the velocity, since the boosted sea is a minimum.

\textit{Galilean limit.} For $E_\pi=m+\pi^2/2m$, $E_\pi-v\pi_z=(\bm\pi-mv\hat z)^2/2m+{\rm const}$, and Eq.~\eqref{eq:fmin} becomes a sphere displaced by $mv$. The displaced sphere is the Galilean boost of the sea and is exact in the non-relativistic limit. To second order in $\sigma_B=x_Bv_B$ the boosted Fermi surface, in polar coordinates about the origin of momentum space, is the displaced one stretched along the motion (Sec.~\ref{sec:disp}):
\begin{equation}
k_F^{\rm boost}(\theta)-k_F^{\rm disp}(\theta)=\frac{k_B\,\sigma_B^2}{2x_B^2}\cos^2\theta+O(\sigma_B^3).\label{eq:stretch}
\end{equation}
The stretching is the momentum-space counterpart of the Lorentz contraction of a moving fluid element. The contraction raises the lab-frame density by $\gamma_B$ at fixed rest-frame density, and since the phase-space density of a degenerate sea is fixed, the occupied momentum volume grows by the same factor along the motion. A displaced sphere keeps its volume and so describes a fluid whose rest-frame density drops by $1/\gamma_B$. The effect scales with $k_B^2/x_B^2$, which at $0.30\,\fmu^{-3}$ is $0.55$--$0.66$ for the neutrons and $0.22$--$0.34$ for the protons of our five main sets.

\textit{Covariance.} $\Lambda$ depends on the invariants $n^2$, $p^2$ and $x^2$, that is, on rest-frame densities and the relative velocity. A boosted sea is a perfect fluid in its own rest frame with rest density $k_B^3/3\pi^2$ for any $K$. For a displaced sphere $k_B$ fixes the lab-frame density, so the rest density changes with $K$, and the stress of the sea differs from that of a perfect fluid at second order in $K$ (Sec.~\ref{sec:disp}).

To the order needed, the two descriptions give the same energy, currents and momentum density. They differ in the stress: the stretched sea carries the momentum flux $(\varepsilon_B+P_B)\gamma_B^2v_B^2$ of a moving perfect fluid, and the displaced sphere carries less by $k_B^5\sigma_B^2/(15\pi^2x_B^3)$. Since $\cA$ is fixed by the momentum flux at second order in $K$, this difference decides the entrainment coefficient. The equation of state and the stars depend only on the static master function and are unaffected.

\subsection{Averaged stress tensor and master function}\label{sec:T}

The averaged stress tensor is $\mean{T^{\mu\nu}}=\sum_B\mean{\bar\psi_B\gamma^\mu k^\nu\psi_B}+g^{\mu\nu}\mathcal L_m$, with the canonical momentum $k^\nu=\pi^\nu+V_B^\nu$ \cite{Comer:2002dm}. With Eqs.~\eqref{eq:curr} and \eqref{eq:Tkin},
\begin{equation}
\mean{T^{\mu\nu}}=\sum_B\Big[x_Bn_B\,u_B^\mu u_B^\nu+P_B\,g^{\mu\nu}+n_Bu_B^\mu V_B^\nu\Big]+g^{\mu\nu}\mathcal L_m .\label{eq:Tboost}
\end{equation}
Its components are given in Appendix~\ref{app:boost}. It is symmetric, since by the field equations $n^\mu V_n^\nu+p^\mu V_p^\nu=g_\omega^2\omega^\mu\omega^\nu/\ctw+g_\rho^2\rho_3^\mu\rho_3^\nu/\ctr$. Writing $x_Bn_Bu_B^\mu u_B^\nu=n_B^\mu\,x_Bu_B^\nu$ and adding the leptons as a perfect fluid comoving with the protons, we obtain with Eq.~\eqref{eq:muboost}
\begin{equation}
\mean{T^\mu{}_\nu}=\Psi\,\delta^\mu{}_\nu+n^\mu\mu_\nu+p^\mu\chi_\nu,\quad \Psi=P_n+P_p+P_\ell+\mathcal L_m .\label{eq:Ttwo}
\end{equation}
This is the two-fluid form~\eqref{eq:Tmn}, exact at any $K$, so Eqs.~\eqref{eq:ABCT} and \eqref{eq:Lam47} are consistent. Equation~\eqref{eq:Lam47} gives
\begin{gather}
\Lambda=-\Big[\varepsilon_n+\varepsilon_p+\varepsilon_\ell+\sqrt{\Xw}\,J_\omega\nonumber\\
+\sqrt{\Xr}\,J_\rho-\mathcal L_m(\sigma,\Xw,\Xr)\Big],\nonumber\\
J_\omega^2=n^2+p^2+2x^2,\qquad J_\rho^2=\tfrac14\big(n^2+p^2-2x^2\big),\label{eq:LamK}
\end{gather}
where $J_\omega$ and $J_\rho$ are the magnitudes of the baryon and isospin currents, $\sqrt{\Xw}$ and $\sqrt{\Xr}$ those of the $\omega$ and $\rho$ fields, and $\varepsilon_B(k_B,\ms)$ and $\varepsilon_\ell(n_p)$ are rest-frame energy densities. Equation~\eqref{eq:LamK} replaces Eqs.~(26) and (27) of \cite{Kheto:2013kfa}; for constant couplings it is the energy density of \cite{Sourie:2016hrk}. The relative motion enters only through $x^2$ in $J_\omega$ and $J_\rho$.

\subsection{Entrainment coefficients}\label{sec:coef}

Inserting Eq.~\eqref{eq:Ttwo} in Eq.~\eqref{eq:ABCT} and using $u_{n\nu}=n_\nu/n_n$, $u_{p\nu}=p_\nu/n_p$ and Eq.~\eqref{eq:V} gives
\begin{equation}
\boxed{\begin{aligned}\cA&=\ctw-\tfrac14\ctr,\\ \cB&=\frac{x_n}{n_n}+\ctw+\tfrac14\ctr,\\ \cC&=\frac{x_p+\mu_e}{n_p}+\ctw+\tfrac14\ctr,\end{aligned}}\label{eq:ABCexact}
\end{equation}
exactly at any $K$, with the screened couplings evaluated on the fields at that $K$. The derivatives~\eqref{eq:ABCdef} of Eq.~\eqref{eq:LamK} give the same result. $\Lambda$ is stationary in $\sigma$, $\sqrt{\Xw}$ and $\sqrt{\Xr}$, because the stationarity conditions are the field equations, so only the explicit $x^2$ dependence of $J_\omega$ and $J_\rho$ contributes. With $\partial\Lambda/\partial J_\omega=-\sqrt{\Xw}=-\ctw J_\omega$ and $\partial\Lambda/\partial J_\rho=-\ctr J_\rho$,
\begin{equation}
\cA=-\pd{\Lambda}{x^2}=\ctw-\tfrac14\ctr ,\label{eq:envelope}
\end{equation}
and $\cB$ and $\cC$ follow in the same way from $\partial\varepsilon_B/\partial n_B=x_B$ and $\partial\varepsilon_\ell/\partial n_p=\mu_e$. We have also carried out the calculation of \cite{Kheto:2013kfa} literally at finite $K$ with boosted seas, building $\mean{T^{\mu\nu}}$ from the sea averages without using Eq.~\eqref{eq:ABCexact}, and recover Eq.~\eqref{eq:ABCexact} at every $K$ (Appendix~\ref{app:finiteK} and Table~\ref{tab:routes}).

Equation~\eqref{eq:ABCexact} answers (Q1). The nonlinear couplings enter the entrainment only by screening the vector couplings, $\Cw\to\ctw$ and $\Cr\to\ctr$. The coefficient $\cA$ is the exchange of $\omega$ and $\rho$ mesons between the two currents: a proton current sources spatial $\omega$ and $\rho$ fields, which act on the neutrons as a vector potential, so that neutrons of zero canonical momentum carry a current. Neutrons and protons have opposite isospin, so the $\rho$ exchange enters with the opposite sign and a factor $\tfrac14$. For two free Fermi gases $\cA=0$.

\subsection{Slow rotation and the limit $K\to0$}\label{sec:K0}

Slow rotation needs $\Lambda$ to second order in $K$ \cite{Comer:2002dm}; the background at $K=0$ and the expansion in $K$ are worked out in Appendices~\ref{app:K0} and \ref{app:slow}. At first order, Eq.~\eqref{eq:vel} gives $v_n=-V_n^z/x_n$ and $v_p=(K-V_p^z)/x_p$, the velocities of the centres of the displaced spheres of \cite{Kheto:2013kfa}, so the currents and spatial fields are their Eqs.~(A5)--(A10) with $c^2_\omega\to\ctw$ and $c^2_\rho\to\ctr$ (Appendix~\ref{app:slow}). At second order the anisotropy is the two-fluid value, $\mean{T^{zz}}-\mean{T^{xx}}=n^z\mu_z+p^z\chi_z$, and the expansion parameter is
\begin{equation}
x^2-np=\tfrac12n_nn_p\Delta^2+O(\Delta^4).\label{eq:x2np}
\end{equation}
The limit $K\to0$ of Eq.~\eqref{eq:ABCexact} is therefore immediate. With the leptons as free relativistic gases, $-\Lambda|_0$ is the energy density of $npe\mu$ matter,
\begin{widetext}
\begin{align}
\Lambda|_0=&-\frac{\tilde c_\omega^4}{18\pi^4c_\omega^2}\big(k_n^3+k_p^3\big)^2-\frac{\tilde c_\rho^4}{72\pi^4c_\rho^2}\big(k_p^3-k_n^3\big)^2\nonumber\\
&-\frac{\zeta\,\tilde c_\omega^8}{648\pi^8}\big(k_n^3+k_p^3\big)^4-\frac{\Lv\,\tilde c_\omega^4\tilde c_\rho^4}{108\pi^8}\big(k_n^3+k_p^3\big)^2\big(k_p^3-k_n^3\big)^2\nonumber\\
&-\frac{\Ls\,\tilde c_\rho^4}{72\pi^4}\big(2m-3m_*|_0\big)\big(m-m_*|_0\big)\big(k_p^3-k_n^3\big)^2\nonumber\\
&-\frac{1}{4\pi^2}\Big(k_n^3\sqrt{k_n^2+m_*|_0^2}+k_p^3\sqrt{k_p^2+m_*|_0^2}\Big)\nonumber\\
&-\frac14c_\sigma^{-2}\Big[\big(2m-m_*|_0\big)\big(m-m_*|_0\big)+m_*|_0\Big(bmc_\sigma^2\big(m-m_*|_0\big)^2+cc_\sigma^2\big(m-m_*|_0\big)^3\Big)\Big]\nonumber\\
&-\frac13bm\big(m-m_*|_0\big)^3-\frac14c\big(m-m_*|_0\big)^4\nonumber\\
&-\sum_{\ell=e,\mu}\frac{1}{8\pi^2}\bigg(k_\ell\big[2k_\ell^2+m_\ell^2\big]\sqrt{k_\ell^2+m_\ell^2}-m_\ell^4\ln\bigg[\frac{k_\ell+\sqrt{k_\ell^2+m_\ell^2}}{m_\ell}\bigg]\bigg),\label{eq:Lam0}
\end{align}
\end{widetext}
with $k_e^3+k_\mu^3=k_p^3$. This generalises Eq.~(28) of \cite{Kheto:2013kfa}; without the $U(\sigma)$ terms it would miss $-\Lambda|_0$ by 1--7\%. The chemical potentials and the pressure are
\begin{align}
\mu|_0&=-\frac{\pi^2}{k_n^2}\pd{\Lambda}{k_n}\Big|_0=x_n+\frac{\ctw}{3\pi^2}\big(k_n^3+k_p^3\big)\nonumber\\
&\qquad-\frac{\ctr}{12\pi^2}\big(k_p^3-k_n^3\big),\nonumber\\
\chi|_0&=-\frac{\pi^2}{k_p^2}\pd{\Lambda}{k_p}\Big|_0=x_p+\mu_e+\frac{\ctw}{3\pi^2}\big(k_n^3+k_p^3\big)\nonumber\\
&\qquad+\frac{\ctr}{12\pi^2}\big(k_p^3-k_n^3\big),\nonumber\\
\Psi|_0&=\Lambda|_0+\tfrac{1}{3\pi^2}\big(\mu|_0k_n^3+\chi|_0k_p^3\big),\label{eq:mu0}
\end{align}
with $x_B=\sqrt{k_B^2+\ms|_0^2}$. The coefficients are
\begin{equation}
\cA|_0=\ctw-\tfrac14\ctr ,\label{eq:A0}
\end{equation}
the off-diagonal element of the Landau-liquid matrix (Sec.~\ref{sec:landau}) and, for constant couplings, Eq.~(74c) of \cite{Sourie:2016hrk}, and
\begin{align}
\cB|_0&=\frac{3\pi^2x_n}{k_n^3}+\ctw+\tfrac14\ctr=\frac{3\pi^2\mu|_0}{k_n^3}-\cA|_0\frac{k_p^3}{k_n^3},\nonumber\\
\cC|_0&=\frac{3\pi^2(x_p+\mu_e)}{k_p^3}+\ctw+\tfrac14\ctr=\frac{3\pi^2\chi|_0}{k_p^3}-\cA|_0\frac{k_n^3}{k_p^3}.\label{eq:B0C0}
\end{align}
For $\zeta=\Lv=\Ls=0$ these are Eqs.~(32)--(34) of \cite{Kheto:2013kfa} without the terms that carry the factor $\mu^{-2}|_0$, which come from the displaced spheres (Sec.~\ref{sec:disp}). The $\rho$ term enters with $-\tfrac14\ctr$, as in their Eq.~(32); their numerical results for the $\rho$-meson models used $+\tfrac14c_\rho^2$ (Sec.~\ref{sec:kb14}). The quantities that depend only on $\Lambda|_0$ are the same for both descriptions of the seas: the equation of state, the stars, and the coefficients of slowly rotating equilibria,
\begin{widetext}
\begin{align}
\cA^0_0|_0&=\pd{\mu|_0}{n_p}=\frac{\ms|_0}{x_n}\pd{\ms}{n_p}-\pd{(\gw)}{n_p}+\frac12\pd{(\gr)}{n_p},\qquad
\cB^0_0|_0=\pd{\mu|_0}{n_n}=\frac{\pi^2}{k_nx_n}+\frac{\ms|_0}{x_n}\pd{\ms}{n_n}-\pd{(\gw)}{n_n}+\frac12\pd{(\gr)}{n_n},\nonumber\\
\cC^0_0|_0&=\pd{\chi|_0}{n_p}=\frac{\pi^2}{k_px_p}+\frac{\ms|_0}{x_p}\pd{\ms}{n_p}-\pd{(\gw)}{n_p}-\frac12\pd{(\gr)}{n_p}+\pd{\mu_e}{n_p},\label{eq:A00}
\end{align}
\end{widetext}
which generalise Eqs.~(35)--(37) of \cite{Kheto:2013kfa}. The density derivatives of $\ms$, $\gw$, $\gr$ and $\mu_e$ are given in Appendix~\ref{app:K0}.

Beyond $K\to0$ the screened couplings in Eq.~\eqref{eq:ABCexact} depend on $x^2$ through $J_\omega$ and $J_\rho$, so $\cA=\cA|_0(1+\kappa\Delta^2)$, with $\kappa$ set by $\zeta$, $\Lv$ and $\Ls$ alone. For GL and NL3 $\kappa=0$, and for the other sets $|\kappa|\le0.024$ between $0.16$ and $0.6\,\fmu^{-3}$. Superfluidity limits the relative velocity to below about $10^7$\,cm\,s$^{-1}$ \cite{Sourie:2016hrk}, where $|\kappa|\Delta^2<3\times10^{-9}$, so the coefficients at $K\to0$ describe the matter.

\subsection{Entrainment matrix, sum rule and exact relations}\label{sec:Y}

Inverting Eq.~\eqref{eq:munu} gives the entrainment matrix and the relativistic mass-density matrix $\rho_{ik}$ \cite{Comer:2002dm,Andreev:1976},
\begin{align}
Y_{nn}&=\frac{\rho_{nn}}{m^2}=\frac{\cC|_0}{\Delta_0},\qquad Y_{pp}=\frac{\rho_{pp}}{m^2}=\frac{\cB|_0}{\Delta_0},\nonumber\\
Y_{np}&=\frac{\rho_{np}}{m^2}=-\frac{\cA|_0}{\Delta_0},\qquad \Delta_0=\cB|_0\cC|_0-\cA|_0^2 .\label{eq:Y}
\end{align}
The time components of Eq.~\eqref{eq:munu} give the relativistic sum rule \cite{Gusakov:2005jx,Gusakov:2009kc}
\begin{equation}
\sum_{k=n,p}Y_{ik}\,\mu_k=n_i ,\label{eq:sumrule}
\end{equation}
with $\mu_n=\mu|_0$ and $\mu_p=\chi|_0$. With boosted seas every component of Eq.~\eqref{eq:munu} holds at any $K$, so $-u_n^\nu\mu_\nu$ equals the neutron chemical potential at any relative velocity. The entrainment parameters in the zero-momentum and zero-velocity frames of the neutrons are \cite{Comer:2002dm}
\begin{equation}
\varepsilon_{\rm mom}=\frac{m}{n_n}\frac{\cA|_0}{\Delta_0}=-\frac{\rho_{np}}{mn_n},\qquad \varepsilon_{\rm vel}=\frac{\cA|_0\,n_n}{m},\label{eq:eps}
\end{equation}
as in Eqs.~(69)--(72) of Ref.~\cite{Comer:2002dm} and Eqs.~(39)--(40) of Ref.~\cite{Kheto:2013kfa}. Two exact consequences of Eq.~\eqref{eq:B0C0} help to read the results. With $\Psi|_0-\Lambda|_0=\mu|_0n_n+\chi|_0n_p$,
\begin{gather}
\Delta_0=\frac{\mu|_0\chi|_0-\cA|_0(\Psi|_0-\Lambda|_0)}{n_nn_p},\nonumber\\
\varepsilon_{\rm mom}=\frac{m\,\cA|_0\,n_p}{\mu|_0\chi|_0-\cA|_0(\Psi|_0-\Lambda|_0)} .\label{eq:epsexact}
\end{gather}
The momentum-frame entrainment is proportional to the proton density and grows as $\cA|_0(\Psi|_0-\Lambda|_0)$ approaches $\mu|_0\chi|_0$, where the two-fluid matter would become unstable. Positivity of $\cC|_0$ requires $\cA|_0n_n<\chi|_0$, so $\varepsilon_{\rm vel}$ is bounded by $\chi|_0/m$, which can exceed unity (Sec.~\ref{sec:res}). Charge neutrality and $\beta$ equilibrium require $k_p^3=k_e^3+k_\mu^3$, $\mu|_0=\chi|_0$ and $\mu_\mu=\mu_e$.

\section{Parameter sets and families}\label{sec:sets}

In this study, we consider the eleven parameter sets listed in Table~\ref{tab:couplings}.
GL~\cite{Glendenning:1984jr} and NL3~\cite{Lalazissis:1996rd} are the $\sigma$--$\omega$--$\rho$ models of Ref.~\cite{Kheto:2013kfa}, providing our bridge back to that earlier study. The NL3$\omega\rho$ and NL3$\sigma\rho$ models extend NL3 by incorporating $\Lambda_v = 0.03$ and $\Lambda_s = 0.02$, respectively ~\cite{Horowitz:2000xj}. In both cases, $\Cr$ is refitted so that the symmetry energy matches NL3 at $k_F = 1.15\text{ fm}^{-1}$ ($n_b \simeq 0.10\text{ fm}^{-3}$). BigApple~\cite{Fattoyev:2020cws}, FSU2H, and FSU2R~\cite{Tolos:2016hhl,Tolos:2017lgv} include both $\zeta$ and $\Lv$. By contrast, Z271, Z271$\sigma\rho$~\cite{Horowitz:2000xj}, IUFSU~\cite{Fattoyev:2010mx}, and FSU-V cannot support a $2\,\Msun$ neutron star, are shown in Table~\ref{tab:nmp}. So we retain those parameter sets only in the first two tables. The couplings for BigApple, IUFSU, and FSU-V are taken from the compilation of Ref.~\cite{Sun:2023xkg}. GL and NL3 sets serve as the link to paper \cite{Kheto:2013kfa} and Sec.~\ref{sec:res} presents results for the five remaining sets whose satisfied maximum mass constrain.

The core consists of neutrons, protons, electrons, and muons in $\beta$ equilibrium, matched to a compressible-liquid-drop crust constructed with the same parameter set.
The two phases are joined by a Maxwell construction (Appendix~\ref{app:maxwell}), such that at the transition pressure $P_M$ the Gibbs energies per baryon are equal and the baryon density jumps discontinuously from $n_1$ in the crust to $n_2$ in the core.
By contrast, matching the two energy densities directly at fixed $n_b$ would introduce a small discontinuity in the baryon chemical potential.
Across the five viable parameter sets, the crust--core transition occurs at $n_2 = 0.080\text{--}0.108\,\mathrm{fm}^{-3}$.
This matching procedure affects only the global stellar structure; the core microphysics---including all entrainment coefficients as functions of $n_b$---remains independent of the join, and entrainment is evaluated throughout the core region ($n_b \ge n_2$).

To separate the slope $L$ of the symmetry energy from its value, we use three families of models.
In all three, the symmetry energy is kept fixed at $k_F = 1.15\,\mathrm{fm}^{-1}$(Appendix~\ref{app:beta}).
The first family adds $\Lambda_v = 0.01\text{--}0.035$ to NL3, while the second adds $\Lambda_s = 0.005\text{--}0.02$.
Since FSU2H already has $\Lambda_v = 0.045$, the third family is a separate model that includes all three nonlinear terms: it starts from an FSU2H base with $\zeta = 0.008$ and $\Lambda_v = 0.01$, and then adds $\Lambda_s = 0\text{--}0.02$.
Within each family, the isoscalar part stays the same, and $L$ decreases from $88\text{--}96$ to $50\text{--}58\,\mathrm{MeV}$ (Table~IV).

\begin{table*}[t]\centering\footnotesize
\caption{Coupling constants of the eleven parameter sets are shown in here. $\Cs$, $\Cw$ and $\Cr$ are in $\fmu^2$; $b$, $c$, $\zeta$, $\Lv$ and $\Ls$ are dimensionless. The last four parameter Sets  do not reach the $2\,\Msun$ maximum-mass constraint.\label{tab:couplings}
} 
\begin{tabular}{lcccccccc}\toprule
Set & $\Cs$ & $\Cw$ & $\Cr$ & $b$ & $c$ & $\zeta$ & $\Lv$ & $\Ls$\\\midrule
GL & 12.6840 & 7.1480 & 4.4100 & 0.0056100 & $-$0.0069860 & 0.0000 & 0.0000 & 0.000\\
NL3 & 15.7390 & 10.5300 & 5.3240 & 0.0020550 & $-$0.0026500 & 0.0000 & 0.0000 & 0.000\\
NL3$\omega\rho$ & 15.7390 & 10.5300 & 8.5022 & 0.0020550 & $-$0.0026500 & 0.0000 & 0.0300 & 0.000\\
NL3$\sigma\rho$ & 15.7390 & 10.5300 & 8.9596 & 0.0020550 & $-$0.0026500 & 0.0000 & 0.0000 & 0.020\\
BigApple & 14.9971 & 9.6459 & 13.4145 & 0.0027706 & $-$0.0036231 & 0.0007 & 0.0474 & 0.000\\
FSU2H & 16.1611 & 10.7802 & 13.1943 & 0.0021307 & $-$0.0022164 & 0.0080 & 0.0450 & 0.000\\
FSU2R & 16.9258 & 11.5983 & 13.8066 & 0.0016459 & $-$0.0002800 & 0.0240 & 0.0450 & 0.000\\
\midrule
Z271 & 8.9032 & 4.4883 & 6.0337 & 0.0032850 & 0.0260570 & 0.0600 & 0.0000 & 0.000\\
Z271$\sigma\rho$ & 8.9032 & 4.4883 & 6.9222 & 0.0032850 & 0.0260570 & 0.0600 & 0.0000 & 0.020\\
IUFSU & 16.0252 & 10.8001 & 12.3527 & 0.0018004 & 0.0000493 & 0.0300 & 0.0460 & 0.000\\
FSU-V & 18.0835 & 13.0076 & 14.7274 & 0.0007564 & 0.0039673 & 0.0600 & 0.0300 & 0.010\\
\bottomrule\end{tabular}\end{table*}

\begin{table*}[t]\centering\footnotesize
\caption{Properties of symmetric nuclear matter at saturation for each parameter set: density $n_0$, binding energy per nucleon $E/A$, incompressibility $K$, symmetry energy $J$ and its slope $L$. Also listed are the maximum mass, its radius and its central baryon density $n_c$. Densities are in $\fmu^{-3}$, energies in MeV and radii in km. The crust is joined to the core by a Maxwell construction. The last four parameter Sets  do not reach the $2\,\Msun$ maximum-mass constraint.(Sec.~\ref{sec:sets}).}\label{tab:nmp}
\begin{tabular}{lcccccccccc}\toprule
Set & $n_0$ & $E/A$ & $K$ & $\ms/m$ & $J$ & $L$ & $M_{\max}\,(\Msun)$ & $R(M_{\max})$ & $R_{1.4}$ & $n_c$\\\midrule
GL & 0.1530 & $-$16.30 & 200.1 & 0.700 & 32.48 & 94.6 & 2.315 & 11.34 & 13.11 & 0.939\\
NL3 & 0.1482 & $-$16.24 & 271.9 & 0.595 & 37.29 & 118.2 & 2.775 & 13.29 & 14.58 & 0.668\\
NL3$\omega\rho$ & 0.1482 & $-$16.24 & 271.9 & 0.595 & 31.70 & 55.3 & 2.754 & 13.00 & 13.73 & 0.688\\
NL3$\sigma\rho$ & 0.1482 & $-$16.24 & 271.9 & 0.595 & 31.88 & 58.4 & 2.768 & 13.07 & 13.82 & 0.680\\
BigApple & 0.1546 & $-$16.35 & 227.1 & 0.610 & 31.34 & 39.8 & 2.601 & 12.42 & 13.16 & 0.759\\
FSU2H & 0.1504 & $-$16.27 & 238.1 & 0.593 & 30.56 & 44.5 & 2.377 & 12.37 & 13.29 & 0.801\\
FSU2R & 0.1504 & $-$16.27 & 238.1 & 0.593 & 30.70 & 46.9 & 2.050 & 11.66 & 12.96 & 0.943\\
\midrule
Z271 & 0.1484 & $-$16.24 & 271.1 & 0.800 & 35.91 & 98.8 & 1.720 & 11.42 & 13.31 & 1.066\\
Z271$\sigma\rho$ & 0.1484 & $-$16.24 & 271.1 & 0.800 & 34.08 & 76.6 & 1.656 & 10.91 & 12.56 & 1.168\\
IUFSU & 0.1545 & $-$16.39 & 231.3 & 0.609 & 31.30 & 47.2 & 1.940 & 11.24 & 12.59 & 1.027\\
FSU-V & 0.1481 & $-$16.26 & 229.6 & 0.611 & 30.96 & 49.5 & 1.727 & 10.81 & 12.30 & 1.154\\
\bottomrule\end{tabular}\end{table*}

\begin{table*}[t]\centering\footnotesize
\caption{Entrainment in stars of $1.4\,\Msun$ and of maximum mass. $R$ in km, $n_c$ in $\fmu^{-3}$. Interface values are at the crust--core boundary $n_2$ of the Maxwell construction.}\label{tab:central}
\begin{tabular}{lccccccccccc}\toprule
 & \multicolumn{4}{c}{$1.4\,\Msun$} & \multicolumn{5}{c}{$M_{\max}$} & \multicolumn{2}{c}{interface}\\
\cmidrule(lr){2-5}\cmidrule(lr){6-10}\cmidrule(lr){11-12}
Set & $R$ & $n_c$ & $\varepsilon_{\rm mom}$ & $\varepsilon_{\rm vel}$ & $M$ & $R$ & $n_c$ & $\varepsilon_{\rm mom}$ & $\varepsilon_{\rm vel}$ & $\varepsilon_{\rm mom}$ & $\varepsilon_{\rm vel}$\\\midrule
NL3$\omega\rho$ & 13.73 & 0.292 & 0.0973 & 0.546 & 2.754 & 13.00 & 0.688 & 0.1766 & 1.292 & 0.0063 & 0.145\\
NL3$\sigma\rho$ & 13.82 & 0.287 & 0.1048 & 0.537 & 2.768 & 13.07 & 0.680 & 0.1965 & 1.206 & 0.0060 & 0.146\\
BigApple & 13.16 & 0.329 & 0.1000 & 0.565 & 2.601 & 12.42 & 0.759 & 0.1694 & 1.242 & 0.0100 & 0.159\\
FSU2H & 13.29 & 0.329 & 0.0999 & 0.560 & 2.377 & 12.37 & 0.801 & 0.1575 & 1.029 & 0.0094 & 0.165\\
FSU2R & 12.96 & 0.385 & 0.1004 & 0.549 & 2.050 & 11.66 & 0.943 & 0.1396 & 0.875 & 0.0092 & 0.164\\
\bottomrule\end{tabular}\end{table*}

\begin{table}[t]\centering\footnotesize\setlength{\tabcolsep}{3.5pt}
\caption{The three families. $\Cr$ in $\fmu^2$, $J$ and $L$ in MeV. $\varepsilon_{\rm mom}$ at $n_b=0.16\,\fmu^{-3}$. X: FSU2H base with $\zeta=0.008$ and $\Lv=0.01$.}\label{tab:families}
\begin{tabular}{lccccc}\toprule
Member & $\Cr$ & $J$ & $L$ & $M_{\max}$ & $\varepsilon_{\rm mom}$\\\midrule
NL3, $\Lv=$0.01 & 6.0818 & 34.98 & 87.8 & 2.742 & 0.0305\\
NL3, $\Lv=$0.02 & 7.0912 & 33.16 & 68.2 & 2.749 & 0.0274\\
NL3, $\Lv=$0.03 & 8.5022 & 31.70 & 55.3 & 2.754 & 0.0250\\
NL3, $\Lv=$0.035 & 9.4416 & 31.06 & 50.6 & 2.757 & 0.0241\\
\midrule
NL3, $\Ls=$0.005 & 5.9251 & 35.59 & 95.7 & 2.768$^\dagger$ & 0.0326\\
NL3, $\Ls=$0.01 & 6.6791 & 34.15 & 79.4 & 2.767 & 0.0303\\
NL3, $\Ls=$0.015 & 7.6531 & 32.93 & 67.3 & 2.767 & 0.0283\\
NL3, $\Ls=$0.02 & 8.9596 & 31.88 & 58.4 & 2.768 & 0.0266\\
\midrule
X, $\Ls=$0 & 6.2976 & 35.89 & 89.2 & 2.366 & 0.0304\\
X, $\Ls=$0.005 & 7.1646 & 34.45 & 74.4 & 2.373 & 0.0287\\
X, $\Ls=$0.01 & 8.3086 & 33.23 & 63.6 & 2.377 & 0.0270\\
X, $\Ls=$0.02 & 12.2063 & 31.25 & 49.5 & 2.383 & 0.0241\\
\bottomrule\end{tabular}
\begin{flushleft}\footnotesize $^\dagger$No common tangent exists between crust and core for this member; its crust is joined where the energy densities cross, at $P=0.267\,{\rm MeV\,fm^{-3}}$ (Appendix~\ref{app:maxwell}).\end{flushleft}
\end{table}

\begin{table}[t]\centering\footnotesize
\caption{Ratio of $\varepsilon_{\rm mom}$ for the largest and smallest $L$ in each family.}\label{tab:Lsens}
\begin{tabular}{lcccc}\toprule
Family & $0.08$ & $0.16$ & $0.30$ & $0.60\,\fmu^{-3}$\\\midrule
$\Lv$ & 0.879 & 1.266 & 1.216 & 1.080\\
$\Ls$ & 0.879 & 1.226 & 1.182 & 1.090\\
X & 0.833 & 1.263 & 1.177 & 1.056\\
\bottomrule\end{tabular}\end{table}

\section{Results and Discussion}\label{sec:res}

\begin{figure}[t]\centering
\includegraphics[width=\columnwidth]{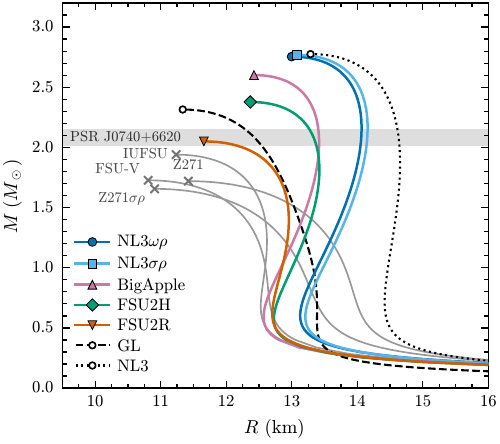}
\caption{Mass--radius relations for the eleven parameter sets of Table~\ref{tab:couplings}. Coloured curves are the five sets used in this work, with symbols at the maximum-mass stars. The black curves show GL (dashed) and NL3 (dotted) of Ref.~\cite{Kheto:2013kfa}, and the grey curves the four sets with $M_{\max}<2\,\Msun$, labelled at their maximum mass. The shaded band is the mass of PSR J0740+6620 \cite{Fonseca:2021wxt}.}\label{fig:MR}
\end{figure}

The mass--radius relations for the considered eleven parameter sets are shown in Fig.~\ref{fig:MR}. The five retained parameter sets produce maximum gravitational masses $M_{\max} = 2.05$--$2.77\,\Msun$ and canonical radii $R_{1.4} = 12.96$--$13.82\,\mathrm{km}$ (Table~\ref{tab:nmp}). At $2.07\,\Msun$, corresponding to the mass of PSR~J0740+6620, the predicted radii are $13.42\,\mathrm{km}$ for BigApple, $13.34\,\mathrm{km}$ for FSU2H, and $14.06$--$14.15\,\mathrm{km}$ for the two NL3-class models, whereas FSU2R fails to reach this mass. These predictions remain consistent with the NICER credible intervals reported by \cite{Riley:2021pdl} and \cite{Miller:2021qha}. Reducing the symmetry-energy slope $L$ at fixed isoscalar couplings decreases $R_{1.4}$ by $0.4\,\mathrm{km}$ in each family while altering $M_{\max}$ by less than $0.02\,\Msun$ (Table~\ref{tab:families}).

\subsection{Dynamical and Landau masses}
\begin{figure}[t]\centering
\includegraphics[width=\columnwidth]{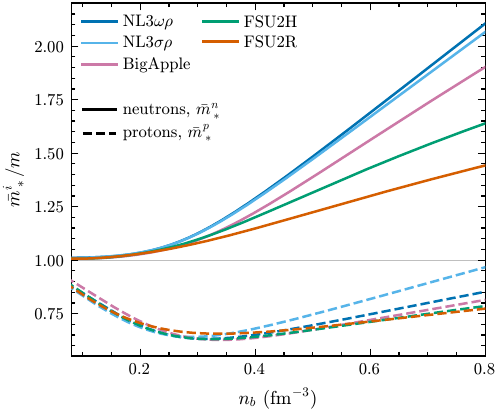}
\caption{Dynamical effective masses of neutrons, $\bar m_*^n$ (solid), and protons, $\bar m_*^p$ (dashed), Eq.~\eqref{eq:mbar}, in units of the nucleon mass $m$, as a function of baryon density $n_b$ for the five parameter sets.}\label{fig:dynmass}
\end{figure}

\begin{figure}[t]\centering
\includegraphics[width=\columnwidth]{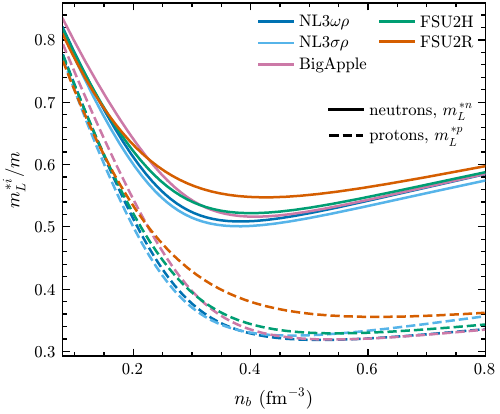}
\caption{Landau effective masses of neutrons, $m_L^{*n}$ (solid), and protons, $m_L^{*p}$ (dashed), $m_L^{*i}=\sqrt{k_i^2+(m-g_\sigma\sigma)^2}$, in units of the nucleon mass $m$, as a function of baryon density $n_b$ for the five parameter sets.}\label{fig:landau}
\end{figure}

We calculate the dynamical  neutron and proton effective masses inverting Eq.~\eqref{eq:munu} at zero relative velocity
\begin{equation}
\bar m_*^n=\mu|_0-\cA|_0\,n_p=n_n \cB|_0,\qquad \bar m_*^p=\chi|_0-\cA|_0\,n_n= n_p \cC|_0,\label{eq:mbar}
\end{equation}
the momentum per particle of each fluid when the other is at rest,  where $n_n$ and $n_p$ are neutron and proton number densities. Dynamical effective masses are plotted in Figure~\ref{fig:dynmass} for five different parameter sets. The neutron effective mass $\bar m_*^n$ increases from its vacuum value $m$ near saturation density to $1.4$--$2.1\,m$ at $n_b = 0.8\,\fmu^{-3}$, tracking the density dependence of $\mu|_0$. By contrast, the proton effective mass $\bar m_*^p$ drops to $0.63$--$0.66\,m$ around $n_b \simeq 0.3\,\fmu^{-3}$ as the entrainment term $\cA|_0 n_n$ cancels most of $\chi|_0$, reflecting strong isospin-asymmetric coupling to the neutron background. The Landau effective masses $m_L^{*i}=\sqrt{k_i^2+(m-\gs)^2}$ (Fig.~\ref{fig:landau}), which exclude meson-exchange rearrangement effects and leptonic contributions, show a deeper suppression in the proton channel, reaching a minimum of $0.32$--$0.36\,m$ over $n_b = 0.47$--$0.62\,\fmu^{-3}$.


\subsection{Entrainment matrix}
\begin{figure}[t]\centering
\includegraphics[width=\columnwidth]{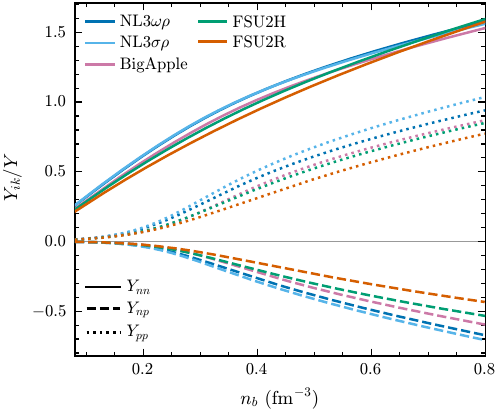}
\caption{Entrainment matrix elements $Y_{nn}$ (solid), $Y_{np}$ (dashed) and $Y_{pp}$ (dotted) from the relativistic Landau-liquid formula \cite{Gusakov:2009kc} with our mean-field input, normalized by $Y=3n_0/\mu_n(3n_0)$, as a function of baryon density $n_b$ for the five parameter sets.}\label{fig:Ylandau}
\end{figure}

\begin{figure}[t]\centering
\includegraphics[width=\columnwidth]{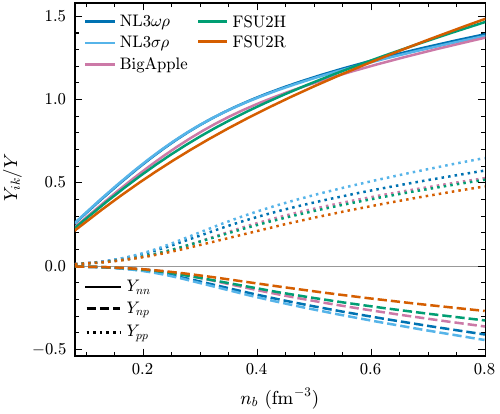}
\caption{Entrainment matrix elements $Y_{nn}$ (solid), $Y_{np}$ (dashed) and $Y_{pp}$ (dotted) from the master function, Eq.~\eqref{eq:Y}, normalized by $Y=3n_0/\mu_n(3n_0)$, as a function of baryon density $n_b$ for the five parameter sets.}\label{fig:Ymaster}
\end{figure}

Figures~\ref{fig:Ylandau} and \ref{fig:Ymaster} show the entrainment matrix $Y_{ik}$, the inverse of the matrix of $\cB$, $\cA$ and $\cC$, normalized by $Y=3n_0/\mu_n(3n_0)$. Figure~\ref{fig:Ylandau} is obtained from the Landau-liquid formula and using our inputs and Fig.~\ref{fig:Ymaster} from our calculations. The diagonal elements are positive and $\cB\cC-\cA^2>0$ at all densities, so $Y_{ik}$ is positive definite throughout the core, as two-fluid stability requires. The off-diagonal element $Y_{np}$ is negative everywhere, which corresponds to $\cA>0$.

Because the boosted Fermi seas give the master function at arbitrary relative velocity (Sec.~\ref{sec:T}), the stability condition can also be tested away from $x^2=np$. We write $x^2=np\,\Gamma$, where $\Gamma=-u_n\cdot u_p$ is the Lorentz factor of the relative motion. In GL, NL3 and NL3$\sigma\rho$ the vector couplings are not screened by the currents, and $\cB\cC-\cA^2$ is independent of $\Gamma$. In the sets with $\zeta$ or $\Lv$ the screening factors depend on $\Xw $ and $\Xr $, and hence on $\Gamma$; there $\cB\cC-\cA^2$ decreases by at most $7\%$ in the core. Positive definiteness therefore holds up to the point at which the isospin current $p^\mu-n^\mu$ becomes null, $\Gamma=(n^2+p^2)/(2np)$. At the centres of the maximum-mass stars of the five sets this point lies at $\Gamma=2.5$--$3.1$, corresponding to relative speeds above $0.9c$. A critical relative velocity, if one exists, is thus far outside the astrophysical range.

Entrainment raises $Y_{nn}=\cC/(\cB\cC-\cA^2)$ above its value without entrainment, $n_n/\mu|_0$. The excess is $2$--$3\%$ at $0.16\,\fmu^{-3}$ and grows to $19$--$36\%$ at $0.6\,\fmu^{-3}$, following the growth of the vector-meson contribution to $\cA$ with density.


\subsection{Entrainment inside stars}
\begin{figure}[t]\centering
\includegraphics[width=\columnwidth]{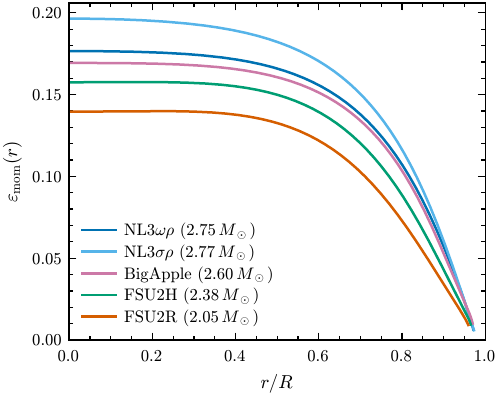}
\caption{Entrainment parameter $\varepsilon_{\rm mom}(r)$ as a function of normalized radius $r/R$ for the maximum-mass stars of the five parameter sets, from the centre to the crust--core boundary $n_2$.}\label{fig:epsmom}
\end{figure}

\begin{figure}[t]\centering
\includegraphics[width=\columnwidth]{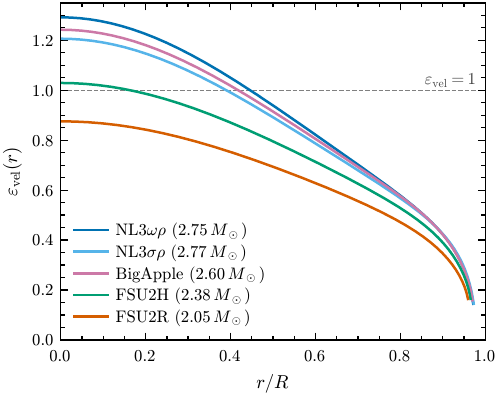}
\caption{Entrainment parameter $\varepsilon_{\rm vel}(r)$ as a function of normalized radius $r/R$ for the maximum-mass stars of the five parameter sets, from the centre to the crust--core boundary $n_2$. The dashed line marks $\varepsilon_{\rm vel}=1$.}\label{fig:epsvel}
\end{figure}

Figures~\ref{fig:epsmom} and \ref{fig:epsvel} show $\varepsilon_{\rm mom}$ and $\varepsilon_{\rm vel}$ in the maximum-mass stars, and Table~\ref{tab:central} gives central and interface values. At $1.4\,\Msun$ the central $\varepsilon_{\rm mom}$ lies between $0.097$ and $0.105$ for all five sets, although their central densities differ by a third. At $M_{\max}$ it lies between $0.140$ (FSU2R) and $0.197$ (NL3$\sigma\rho$). The profile is nearly flat over the inner half of the star, $\varepsilon_{\rm mom}=0.133$--$0.182$ at $r/R=0.5$, and falls by a factor of $15$--$33$ to $0.0060$--$0.0100$ at the crust--core boundary.

Equation~\eqref{eq:epsexact} explains this shape. From the boundary to the centre of the maximum-mass stars $n_p$ grows by a factor of $24$--$35$ (measured from $n_b=0.09\,\fmu^{-3}$), and $\cA|_0(\Psi|_0-\Lambda|_0)/\mu|_0\chi|_0$ rises from $0.13$--$0.17$ at $0.09\,\fmu^{-3}$ to $0.58$--$0.70$ at $0.6\,\fmu^{-3}$, FSU2R having the smallest value. The first factor dominates in the outer core and the second in the inner core, where the matter approaches the two-fluid stability limit. The near-equality of the central values at $1.4\,\Msun$ is a balance between the two: sets with softer high-density matter reach higher central density but have a lower proton fraction.

The velocity-frame parameter exceeds unity in the inner core of four maximum-mass stars, inside $r/R=0.16$--$0.45$; FSU2R stays below. Values above unity are allowed, since positivity of $\cC|_0$ bounds $\varepsilon_{\rm vel}$ by $\chi|_0/m$, which is $1.41$--$1.89$ at $0.6\,\fmu^{-3}$. At the interface $\varepsilon_{\rm vel}=0.145$--$0.165$.


\subsection{The slope of the symmetry energy}
\begin{figure*}[t]\centering
\includegraphics[width=\textwidth]{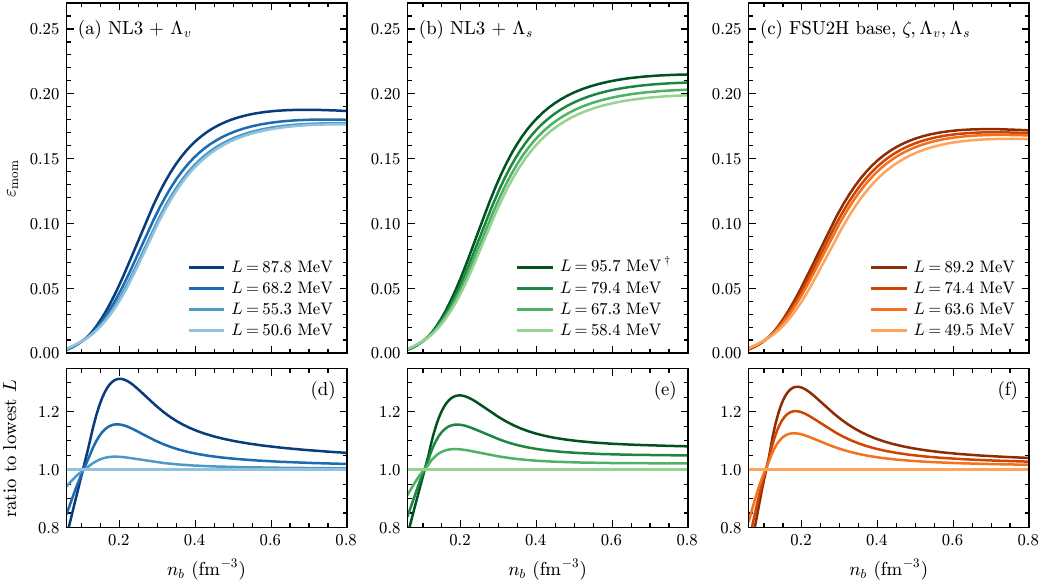}
\caption{Momentum-frame entrainment parameter $\varepsilon_{\rm mom}$ against baryon density $n_b$ in the three families of Table~\ref{tab:families}. Within each family the symmetry energy is fixed at $k_F=1.15\,\fmu^{-1}$ ($n_b\simeq0.10\,\fmu^{-3}$) and only its slope $L$ varies: (a) NL3 with $\Lv=0.01$--$0.035$, (b) NL3 with $\Ls=0.005$--$0.02$, (c) FSU2H base with $\zeta=0.008$, $\Lv=0.01$ and $\Ls=0$--$0.02$. Panels (d)--(f) show the ratio of $\varepsilon_{\rm mom}$ to that of the member with the smallest $L$ in the same family. Darker curves have larger $L$, whose values are given in the legends. $^\dagger$For this member the crust is joined where the crust and core energy densities cross (Table~\ref{tab:families}, Appendix~\ref{app:maxwell}); this affects only the stars, not the curves shown.}\label{fig:families}
\end{figure*}

Figure~\ref{fig:families} and Table~\ref{tab:Lsens} isolate the effect of the symmetry-energy slope $L$. Within each family, the model with the largest $L$ yields the largest momentum-entrainment parameter $\varepsilon_{\rm mom}$ above $0.1\,\fmu^{-3}$---higher by $23$--$27\%$ at $0.16\,\fmu^{-3}$, $18$--$22\%$ at $0.3\,\fmu^{-3}$, and $6$--$9\%$ at $0.6\,\fmu^{-3}$. Below this anchor density the trend reverses, giving a ratio of $0.83$--$0.88$ at $0.08\,\fmu^{-3}$. 
 The proton fraction drives this crossover because all models share nearly the same symmetry energy around $n_b \simeq 0.1\,\fmu^{-3}$, so a larger $L$ makes the symmetry energy stiffer above that density and softer below it.
At $0.16\,\fmu^{-3}$, the proton fraction rises from $0.057$--$0.061$ (smallest $L$) to $0.077$--$0.081$ (largest $L$), and $\varepsilon_{\rm mom}$ tracks $n_p$ as dictated by Eq.~\eqref{eq:epsexact}. By contrast, the velocity-frame parameter---which does not explicitly depend on $n_p$---shifts in the opposite direction and more weakly ($2$--$10\%$). Although the nonlinear terms used to lower $L$ differ across the three families, their ratios agree to within a few percent, showing that $L$ itself governs the trend.

\section{Comparison with previous works}\label{sec:comp}

\subsection{Displaced Fermi spheres}\label{sec:disp}
In the frame of Eq.~\eqref{eq:frame}, \cite{Comer:2002dm} and \cite{Kheto:2013kfa} fill the canonical Fermi spheres $|\bm k|\le k_n$ and $|\bm k-K\hat z|\le k_p$. In kinetic momentum, these spheres retain their shape while their centers shift by $v_n=-V_n^z/x_n$ and $v_p=(K-V_p^z)/x_p$, the first-order solution of Eq.~\eqref{eq:vel}. Consequently, the currents, spatial fields, and momentum density $\mean{T^{0z}}=n_pK$ match those of boosted Fermi seas at first order in $K$. At second order, a displaced sphere carries the anisotropy of an undistorted shifted sphere,
\begin{equation}
\mean{T^{zz}}-\mean{T^{xx}}-\big(n^z\mu_z+p^z\chi_z\big)=-K^2\sum_B\frac{k_B^5}{15\pi^2x_B^3}\,s_B^2,\label{eq:aniso}
\end{equation}
where $s_B$ is the kinetic displacement per unit $K$ [Eq.~\eqref{app:D46}]. The stress tensor therefore departs from two-fluid form at the order that fixes $\cA$, breaking the equivalence among Eqs.~\eqref{eq:ABCdef}, \eqref{eq:ABCT}, and \eqref{eq:Lam47}. Evaluating $\cA|_0$ from Eq.~\eqref{eq:ABCT} yields a piece (I) equal to Eq.~\eqref{eq:A0} plus a piece (II) proportional to the anisotropy in Eq.~\eqref{eq:aniso}, weighted by $\mu^{-2}|_0$ (Appendix~\ref{app:disp}). This provides the closed form of Eq.~(63) in \cite{Comer:2002dm} and Eq.~(32) in \cite{Kheto:2013kfa}.

Table~\ref{tab:routes} illustrates the result. We computed both prescriptions at finite $K$ and extrapolated to $K\to0$. Three routes determine $\cA$: (a) the spatial component of $\mu_\nu=\cB n_\nu+\cA p_\nu$, namely $\cB n^z+\cA p^z=\mu_z=0$ with $\cB$ from the time component; (b) the contraction in Eq.~\eqref{eq:ABCT}; and (c) $\cA=-\partial\Lambda/\partial x^2$ at fixed $n^2$ and $p^2$. For boosted seas, all three routes agree and reproduce Eq.~\eqref{eq:A0}. For displaced spheres, they instead give (I), (I)$+$(II), and (I)$+2\,$(II). At $0.30\,\fmu^{-3}$, term (II) is $3.8$--$6.1\%$ of (I) across the seven models, and route (b) violates the spatial part of Eq.~\eqref{eq:munu} by $3.7$--$5.8\%$. For two free Fermi gases at $n_n=0.152$ and $n_p=0.008\,\fmu^{-3}$, displaced spheres with route (b) give $\cA=0.1050\,\fmu^2$, producing spurious entrainment between non-interacting gases. We therefore conclude that term (II) is an artifact of displaced spheres. In the stars of Sec.~\ref{sec:res}, it would increase $\varepsilon_{\rm mom}$ by $3\%$ at $0.16\,\fmu^{-3}$ and by $15$--$18\%$ at $0.6$--$0.8\,\fmu^{-3}$, though the equation of state and stellar structure are unaffected. Appendix~\ref{app:disp2boost} derives the stretching relation of Eq.~\eqref{eq:stretch} and shows that adding it to the displaced sphere cancels term (II).

\begin{table}[t]\centering\footnotesize\setlength{\tabcolsep}{3pt}
\caption{$\cA$ (fm$^2$) at $n_b=0.30\,\fmu^{-3}$ in $\beta$ equilibrium, from the stress tensor computed at finite $K$ and extrapolated to $K\to0$, by the three routes of Sec.~\ref{sec:disp}: (a) momenta, (b) contraction, Eq.~\eqref{eq:ABCT}, (c) derivative of $\Lambda$.}\label{tab:routes}
\begin{tabular}{lcccccc}\toprule
 & \multicolumn{3}{c}{displaced spheres} & \multicolumn{3}{c}{boosted seas}\\\cmidrule(lr){2-4}\cmidrule(lr){5-7}
Set & (a) & (b) & (c) & (a) & (b) & (c)\\\midrule
GL & 6.0455 & 6.4001 & 6.7547 & 6.0455 & 6.0455 & 6.0455\\
NL3 & 9.1990 & 9.7647 & 10.3304 & 9.1990 & 9.1990 & 9.1990\\
NL3$\omega\rho$ & 9.9839 & 10.3786 & 10.7734 & 9.9839 & 9.9839 & 9.9839\\
NL3$\sigma\rho$ & 10.0779 & 10.5085 & 10.9392 & 10.0779 & 10.0779 & 10.0779\\
BigApple & 9.0746 & 9.4196 & 9.7647 & 9.0746 & 9.0746 & 9.0746\\
FSU2H & 9.1618 & 9.5138 & 9.8657 & 9.1618 & 9.1618 & 9.1618\\
FSU2R & 8.2571 & 8.5738 & 8.8905 & 8.2571 & 8.2571 & 8.2571\\
\midrule
Free gas$^a$ & 0 & 0.1050 & 0.2100 & 0 & 0 & 0\\
\bottomrule\end{tabular}
\begin{flushleft}\footnotesize $^a$All couplings zero, $n_n=0.152$, $n_p=0.008\,\fmu^{-3}$.\end{flushleft}
\end{table}

\subsection{Earlier mean-field results}\label{sec:kb14}
\begin{figure*}[t]\centering
\includegraphics[width=0.9\textwidth]{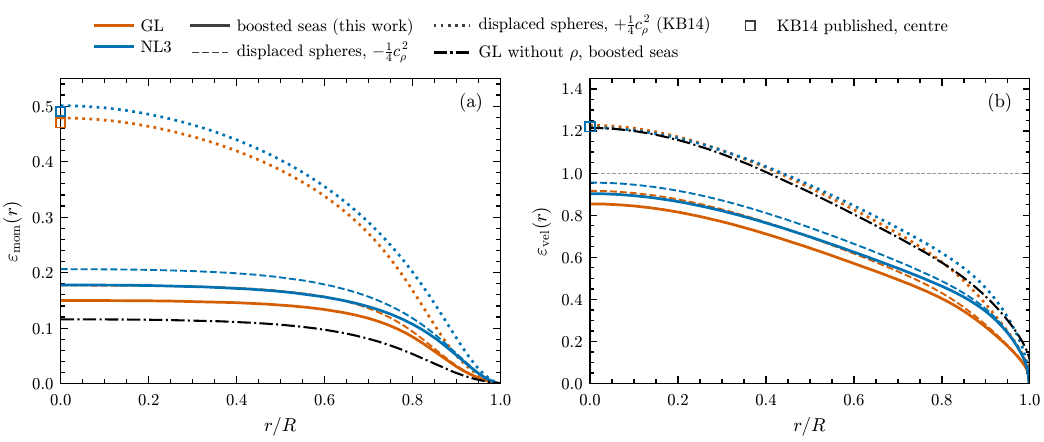}
\caption{Corrected entrainment in the GL and NL3 stars of \cite{Kheto:2013kfa} ($npe$ core, no crust, central $k_n$ of Ref.~\cite{Kheto:2013kfa}). Solid: boosted seas, Eq.~\eqref{eq:A0}. Dashed: displaced spheres, Eq.~\eqref{app:E64}, with $-\tfrac14c_\rho^2$. Dotted: displaced spheres with the $\rho$ exchange reversed, which reproduces the published central values (open squares). Dash-dotted: GL without the $\rho$ meson, boosted seas.}\label{fig:kb14}
\end{figure*}

For $\zeta=\Lv=\Ls=0$ with displaced spheres, our code reproduces the analytic formulas of \cite{Kheto:2013kfa}. For GL without the $\rho$ meson, it gives a central $\varepsilon_{\rm mom}=0.133$, closely matching their $0.134$ (for $npe$ matter, no crust, at their central $k_n$). For GL and NL3 with the $\rho$ meson, the published figures report central values of $\varepsilon_{\rm mom}=0.47$ and $0.49$ with $\varepsilon_{\rm vel}\simeq1.22$, whereas their closed-form expression, Eq.~\eqref{app:E64}, gives $\varepsilon_{\rm mom}=0.177$ and $0.206$ and $\varepsilon_{\rm vel}=0.916$ and $0.955$. Flipping the $\rho$-meson term to $+\tfrac14c_\rho^2$ yields $0.479$ and $0.501$ for $\varepsilon_{\rm mom}$ and $1.227$ and $1.216$ for $\varepsilon_{\rm vel}$, matching the published plots within reading accuracy. This suggests the published $\rho$-meson numerical results used the wrong sign for the $\rho$ exchange, even though the theoretical formula itself is right.
.By contrast, Eq.~(32) of \cite{Kheto:2013kfa} carries the right sign, $-\tfrac14c_\rho^2$, as required by the opposite isospins of neutrons and protons and consistent with the Landau-liquid limit. With boosted Fermi seas, the central values shift to $\varepsilon_{\rm mom}=0.150$ and $0.178$ and $\varepsilon_{\rm vel}=0.854$ and $0.903$, and for GL without the $\rho$ meson to $0.116$ and $1.215$ (Fig.~\ref{fig:kb14}).

This correction overturns one conclusion of \cite{Kheto:2013kfa}, where adding the $\rho$ meson to GL jumped the central $\varepsilon_{\rm mom}$ from $0.134$ to $0.47$. With the proper sign and boosted seas, it rises instead from $0.116$ to $0.150$ ($29\%$): the isovector exchange $-\tfrac14\ctr$ suppresses $\cA|_0$, while the higher proton fraction boosts $\varepsilon_{\rm mom}$ via Eq.~\eqref{eq:epsexact}. Meanwhile, $\varepsilon_{\rm vel}$ drops from $1.22$ to $0.85$ at the center of the GL star and remains below unity throughout the corrected GL and NL3 stars.

\subsection{The Landau-liquid formula}\label{sec:landau}
In the mean-field approximation, the Landau-liquid entrainment matrix is $Y_{ik}=[{\rm diag}(x_n/n_n,x_p/n_p)+G]^{-1}_{ik}$, using the relativistic Landau masses $x_i$ and the interaction matrix $G_{ik}=\ctw+t_it_k\ctr$ with $t_n=-t_p=-\tfrac12$ \cite{Gusakov:2009kc}. By Eq.~\eqref{eq:ABCexact}, the master-function matrix takes the form $\big(\begin{smallmatrix}\cB&\cA\\\cA&\cC\end{smallmatrix}\big)={\rm diag}(x_n/n_n,x_p/n_p)+G+{\rm diag}(0,\mu_e/n_p)$, differing from $Y^{-1}_{ik}$ only by the lepton term. This extends the constant-coupling result of \cite{Sourie:2016hrk} to nonlinear models. Both matrices obey the sum rule in Eq.~\eqref{eq:sumrule}, with $\mu_p=\chi|_0-\mu_e$ for the Landau-liquid matrix and $\mu_p=\chi|_0$ for the master function. Assigning leptons to the proton fluid raises $\chi|_0$ and reduces $\varepsilon_{\rm mom}$, so the Landau formula gives a larger $\varepsilon_{\rm mom}$ by $38$--$45\%$ at $0.3\,\fmu^{-3}$ and $58$--$63\%$ at $0.6\,\fmu^{-3}$. With the displaced-sphere closed form, this gap appeared smaller ($29$--$32\%$ and $37$--$40\%$) because term (II) boosts the master-function value. Comparisons between the two formalisms should therefore specify how leptons are assigned.

\section{Summary and Conclusions}\label{sec:sum}
In this work we have extended the master-function calculation of entrainment to relativistic mean-field models with $\omega^4$, $\omega$--$\rho$ and $\sigma$--$\rho$ couplings. We kept the frame and the stress-tensor formalism of \cite{Comer:2002dm} and \cite{Kheto:2013kfa}, but described each moving Fermi sea as a Lorentz-boosted sea, isotropic in its own rest frame. With this description the averaged stress tensor takes the two-fluid form exactly, the master function is obtained in closed form at any relative velocity, and the coefficients derived from the stress tensor agree with those derived from the master function.

The nonlinear couplings enter the entrainment only through screening of the vector couplings. The entrainment coefficient is then simply the screened meson exchange, $\cA=\ctw-\tfrac14\ctr$, and it depends only weakly on the relative velocity. The velocity-squared terms in the earlier closed forms arise from the displaced Fermi spheres, which do not include the relativistic stretching of a moving sea. These terms make the different routes to $\cA$ disagree, violate the sum rule, produce entrainment even between two free gases, and would increase $\varepsilon_{\rm mom}$ by up to $18\%$ in the core.

When the symmetry energy is fixed at $0.1\,\fmu^{-3}$, the slope $L$ changes $\varepsilon_{\rm mom}$ by about $25\%$ near saturation density and by $6$--$10\%$ at $0.6\,\fmu^{-3}$. This effect comes through the proton fraction.

The master-function matrix is equal to the relativistic Landau-liquid matrix of \cite{Gusakov:2009kc} plus a lepton term. Because the leptons are included in the proton fluid, the master function gives an $\varepsilon_{\rm mom}$ that is smaller by a factor of $1.4$--$1.6$ at $0.3$--$0.6\,\fmu^{-3}$. The exact relation~\eqref{eq:epsexact} explains the shape of the profiles: $\varepsilon_{\rm mom}$ is proportional to $n_p$ and increases as the matter approaches the two-fluid stability limit, while $\varepsilon_{\rm vel}$ is bounded by $\chi|_0/m$.

We also find that the published results of \cite{Kheto:2013kfa} for the $\rho$-meson models were computed with the wrong sign of the $\rho$ exchange. With the sign of their own analytic result and with boosted seas, the central $\varepsilon_{\rm mom}$ of the GL and NL3 stars becomes $0.150$ and $0.178$, instead of $0.47$ and $0.49$. With a Maxwell construction for the crust--core transition, the boundary of the five stars lies at $0.080$--$0.108\,\fmu^{-3}$, where the coupling time is $22$--$32$\,s.

Our calculation is performed at zero temperature, for uniform matter, and in the mean-field approximation, and the stars are treated to lowest order in the relative velocity. It does not include the crust, where Bragg scattering dominates the entrainment, or the pairing gaps, which modify the entrainment at temperatures comparable to the gaps. The model families also use an approximate symmetry energy (Appendix~\ref{app:beta}).

\begin{acknowledgments}
This project has received funding from the European Union's Horizon 2020 research and innovation programme under the Marie Sk\l{}odowska-Curie grant agreement No.~101034371. P. C. acknowledges further support from the grants PID2024-158938NB-I00 funded by MICIU/AEI/10.13039/501100011033 and by ``ERDF A way of making Europe''. P. C. warmly thanks Sayak Datta for many stimulating and insightful discussions that helped shape key ideas in this manuscript.
\end{acknowledgments}

\appendix

\section{Lorentz-boosted Fermi seas}\label{app:boost}

Expectation values in the Fermi sea of species $B$ are $\mean{\bar\psi_B\Gamma\psi_B}=2\int\frac{d^3\pi}{(2\pi)^3}\,f_B(\pi)\,\bar u\Gamma u/(\bar u\gamma^0u)$, the factor 2 coming from the spin sum, and $\bar u\gamma^\mu u/(\bar u\gamma^0u)=\pi^\mu/\pi^0$ with $\pi^0=E_\pi=\sqrt{\pi^2+m_*^2}$. Hence
\begin{align}
\mean{\bar\psi_B\psi_B}&=2\int\frac{d^3\pi}{(2\pi)^3\pi^0}\,\ms f_B,\nonumber\\
\mean{\bar\psi_B\gamma^\mu\psi_B}&=2\int\frac{d^3\pi}{(2\pi)^3\pi^0}\,\pi^\mu f_B,\nonumber\\
\mean{\bar\psi_B\gamma^\mu\pi^\nu\psi_B}&=2\int\frac{d^3\pi}{(2\pi)^3\pi^0}\,\pi^\mu\pi^\nu f_B .\label{app:Bavg}
\end{align}
The measure $d^3\pi/\pi^0$ is Lorentz invariant, and the boosted occupation~\eqref{eq:fboost} depends on $\pi^\mu$ only through $\pi_\mu u_B^\mu$. The three averages are therefore a scalar, a vector along $u_B^\mu$ and a symmetric tensor built from $u_B^\mu u_B^\nu$ and $g^{\mu\nu}$. Their coefficients follow in the rest frame, where $f_B$ is the sphere $|\bm\pi|\le k_B$: the scalar density $\rho_s(k_B,\ms)=(\ms/2\pi^2)[k_Bx_B-m_*^2L_B]$, the density $n_B$, and ${\rm diag}(\varepsilon_B,P_B,P_B,P_B)$, with $L_B=\ln[(k_B+x_B)/\ms]$ and
\begin{align}
\varepsilon_B&=\frac{1}{8\pi^2}\Big[k_Bx_B\big(2k_B^2+m_*^2\big)-m_*^4L_B\Big],\nonumber\\
P_B&=\frac{1}{24\pi^2}\Big[k_Bx_B\big(2k_B^2-3m_*^2\big)+3m_*^4L_B\Big].\label{app:epsP}
\end{align}
This gives Eqs.~\eqref{eq:curr} and \eqref{eq:Tkin}. Since $\ms$ is the same in every frame, the gap equation~\eqref{eq:gapK} with $\mean{\bar\psi\psi}=\rho_s(k_n,\ms)+\rho_s(k_p,\ms)$ does not depend on the velocities; $\ms$ changes with $K$ only through $\Xr $ in the $\Ls$ term.

With $n_B^\mu=n_B\gamma_B(1,0,0,v_B)$, the components of Eq.~\eqref{eq:Tboost} for motion along $z$ are
\begin{align}
\mean{T^{00}}&=\sum_B\big[x_Bn_B\gamma_B^2-P_B+n^0_BV_B^0\big]-\mathcal L_m,\nonumber\\
\mean{T^{0z}}&=\sum_B\big[x_Bn_B\gamma_B^2v_B+n^0_BV_B^z\big],\nonumber\\
\mean{T^{zz}}&=\sum_B\big[x_Bn_B\gamma_B^2v_B^2+P_B+n^z_BV_B^z\big]+\mathcal L_m,\nonumber\\
\mean{T^{xx}}&=\sum_BP_B+\mathcal L_m ,\label{app:Tcomp}
\end{align}
which replace Eqs.~(20)--(23) of \cite{Kheto:2013kfa}. Equation~\eqref{eq:Lam47} then gives
\begin{equation}
\Lambda=\sum_B\big[-x_Bn_B+P_B+n_{B\mu}V^\mu_B\big]+\mathcal L_m .\label{app:Lamfin}
\end{equation}
Here $x_Bn_B-P_B=\varepsilon_B$, and by the field equations $\sum_Bn_{B\mu}V^\mu_B=-g_\omega\omega_\mu J_\omega^\mu-g_\rho\rho_{3\mu}J_\rho^\mu=-\sqrt{\Xw}J_\omega-\sqrt{\Xr}J_\rho$, since $-g_\omega\omega^\mu$ is parallel to $J_\omega^\mu=n^\mu+p^\mu$ and $-g_\rho\rho_3^\mu$ to $J_\rho^\mu=\tfrac12(p^\mu-n^\mu)$. This is Eq.~\eqref{eq:LamK} without the leptons. The same expression follows from the definition of $\Psi$ in Eq.~\eqref{eq:Tmn} with $\Psi=\mean{T^{xx}}$ and Eq.~\eqref{eq:muboost}.

\subsection{Solution at finite $K$}\label{app:finiteK}

For given $(k_n,k_p,K)$ the unknowns $\ms$, $\gw$, $\phi_\omega$, $\gr$, $\phi_\rho$, $v_n$ and $v_p$ solve Eq.~\eqref{eq:gapK}, the time and $z$ components of Eqs.~\eqref{eq:omega} and \eqref{eq:rho}, and the frame conditions~\eqref{eq:vel}. We solve them by Newton iteration with a complex-step Jacobian, starting from the solution at $K=0$, evaluate Eq.~\eqref{app:Tcomp}, and obtain $\Lambda$ from Eq.~\eqref{eq:Lam47} and $\cA$, $\cB$, $\cC$ from Eq.~\eqref{eq:ABCT}. This is the calculation of \cite{Kheto:2013kfa} with boosted seas, and it does not use Eq.~\eqref{eq:ABCexact}. It reproduces Eq.~\eqref{eq:ABCexact} at every $K$ and gives the boosted columns of Table~\ref{tab:routes}.

\section{The limit $K\to0$}\label{app:K0}

\subsection{Effective mass and vector fields}

At $K=0$ the gap equation is
\begin{align}
\ms|_0=m&-\frac{\Cs\,\ms|_0}{2\pi^2}\sum_B\Big[k_Bx_B-m_*|_0^2\,L_B\Big]\nonumber\\
&+bm\Cs(\gs)^2+c\,\Cs(\gs)^3\nonumber\\
&-2\Ls\Cs(\gs)(\gr)^2,\label{app:C23}
\end{align}
the generalisation of Eq.~(A2) of \cite{Comer:2002dm} and \cite{Kheto:2013kfa}, and the static vector equations are
\begin{align}
a_\omega\,\gw&=-\Cw\,(n_n+n_p),\label{app:C24}\\
a_\rho\,\gr&=-\tfrac12\Cr\,(n_p-n_n),\label{app:C25}
\end{align}
with $a_\omega=1+\tfrac{\zeta}{6}\Cw(\gw)^2+2\Lv\Cw(\gr)^2$ and $a_\rho=1+2\Lv\Cr(\gw)^2+2\Ls\Cr(\gs)^2$. They are solved simultaneously at each $(k_n,k_p)$. By Eq.~\eqref{eq:screen}, $\gw=-\ctw(k_n^3+k_p^3)/3\pi^2$ and $\gr=-\ctr(k_p^3-k_n^3)/6\pi^2$ exactly.

\subsection{Master function at $K=0$}

At $x^2=np$, Eq.~\eqref{eq:LamK} is $-\Lambda|_0=\sum_B\varepsilon_B+\varepsilon_\ell-\gw(n_n+n_p)-\tfrac12\gr(n_p-n_n)-\mathcal L_m$. By Eqs.~\eqref{app:C24} and \eqref{app:C25} the vector terms combine into $\Xw /2\Cw+\zeta \Xw ^2/8+\Xr /2\Cr+3\Lv\Xw\Xr+\Ls(\gs)^2\Xr $ with $\Xw=(\gw)^2$ and $\Xr=(\gr)^2$. For the nucleons, $\varepsilon_B+P_B=x_Bn_B$ and $\varepsilon_B-3P_B=\ms\rho_s(k_B,\ms)$ give
\begin{equation}
\varepsilon_B=\frac{k_B^3x_B}{4\pi^2}+\tfrac14\ms\rho_s(k_B,\ms),\label{app:C26}
\end{equation}
and the gap equation replaces $\Cs\mean{\bar\psi\psi}$ by $\gs+bm\Cs(\gs)^2+c\Cs(\gs)^3-2\Ls\Cs(\gs)(\gr)^2$. With $\gs=m-\ms$, $\tfrac14\ms(\gs)/\Cs+(\gs)^2/2\Cs=(2m-\ms)(\gs)/4\Cs$. Adding the leptons as free gases gives Eq.~\eqref{eq:Lam0}, which for $\zeta=\Lv=\Ls=0$ is Eq.~(28) of \cite{Kheto:2013kfa}.

\subsection{Chemical potentials and pressure}

Since $-\Lambda|_0$ is stationary with respect to $\ms$, $\gw$ and $\gr$, only the explicit density dependence contributes to $\mu|_0=-\partial\Lambda|_0/\partial n_n$ and $\chi|_0=-\partial\Lambda|_0/\partial n_p$, the Fermi energies $x_B+V^0_B$ (plus $\mu_e$ for the proton fluid):
\begin{equation}
\mu|_0=x_n-\gw+\tfrac12\gr,\qquad \chi|_0=x_p-\gw-\tfrac12\gr+\mu_e .\label{app:C27}
\end{equation}
We write $\chi^N|_0\equiv x_p-\gw-\tfrac12\gr$ for the nucleon part. The pressure is $\Psi|_0=\Lambda|_0+\mu|_0n_n+\chi|_0n_p$, so $\Psi|_0-\Lambda|_0=\sum_i\mu_in_i$.

\subsection{Density derivatives and static coefficients}

Write the residuals of Eqs.~\eqref{app:C23}--\eqref{app:C25} as $G=0$ with $u=(\ms,\gw,\gr)$. Their Jacobian is
\begin{equation}
J=\begin{pmatrix}F_m&0&F_\rho\\0&\alpha_\omega&\beta_\omega\\\rho_m&\rho_\omega&d_\rho\end{pmatrix},\label{app:C28}
\end{equation}
with
\begin{align}
F_m&=\frac{1}{\ms}\Big[3m-2\ms+3bm\Cs(\gs)^2+3c\Cs(\gs)^3\nonumber\\
&\qquad-6\Ls\Cs(\gs)(\gr)^2\Big]-\frac{\Cs}{\pi^2}\Big(\frac{k_n^3}{x_n}+\frac{k_p^3}{x_p}\Big)\nonumber\\
&\quad+2bm\Cs(\gs)+3c\Cs(\gs)^2-2\Ls\Cs(\gr)^2,\nonumber\\
F_\rho&=4\Ls\Cs(\gs)(\gr),\nonumber\\
\alpha_\omega&=1+\tfrac12\zeta\Cw(\gw)^2+2\Lv\Cw(\gr)^2,\nonumber\\
\beta_\omega&=4\Lv\Cw(\gw)(\gr),\qquad \rho_\omega=4\Lv\Cr(\gr)(\gw),\nonumber\\
\rho_m&=-4\Ls\Cr(\gr)(\gs),\nonumber\\
d_\rho&=1+2\Cr\big[\Lv(\gw)^2+\Ls(\gs)^2\big].\label{app:Cjac}
\end{align}
In $F_m$ we used $\partial\rho_s(k_B,\ms)/\partial\ms=3\rho_s/\ms-k_B^3/(\pi^2x_B)$ and the gap equation. With the sources $b=-\partial G/\partial n_j$, $\partial G/\partial n_n=(\ms\Cs/x_n,+\Cw,-\tfrac12\Cr)$ and $\partial G/\partial n_p=(\ms\Cs/x_p,+\Cw,+\tfrac12\Cr)$, Cramer's rule gives
\begin{align}
\pd{\ms}{n_j}&=\frac{b_1(\alpha_\omega d_\rho-\beta_\omega\rho_\omega)+F_\rho(b_2\rho_\omega-\alpha_\omega b_3)}{\det J},\nonumber\\
\pd{(\gw)}{n_j}&=\frac{F_m(b_2d_\rho-\beta_\omega b_3)+b_1\beta_\omega\rho_m-F_\rho b_2\rho_m}{\det J},\nonumber\\
\pd{(\gr)}{n_j}&=\frac{F_m(\alpha_\omega b_3-b_2\rho_\omega)-b_1\alpha_\omega\rho_m}{\det J},\label{app:C29}
\end{align}
with $\det J=F_m(\alpha_\omega d_\rho-\beta_\omega\rho_\omega)-F_\rho\alpha_\omega\rho_m$. For $\zeta=\Lv=\Ls=0$ these reduce to Eqs.~(A3) and (A4) of \cite{Kheto:2013kfa}. With muons, $k_p^3=k_e^3+k_\mu^3$ and $\mu_\mu=\mu_e$ give
\begin{equation}
\pd{\mu_e}{n_p}=\frac{\pi^2}{\mu_e(k_e+k_\mu)},\label{app:G70}
\end{equation}
which reduces to the electron term of Eq.~(37) of \cite{Kheto:2013kfa} without muons. Since $\partial\Lambda|_0/\partial k_n=-(k_n^2/\pi^2)\mu|_0$, the definitions of the static coefficients [Eqs.~(35)--(37) of Ref.~\cite{Kheto:2013kfa}] reduce to $\cA^0_0|_0=\partial\mu|_0/\partial n_p$, $\cB^0_0|_0=\partial\mu|_0/\partial n_n$ and $\cC^0_0|_0=\partial\chi|_0/\partial n_p$. Differentiating Eq.~\eqref{app:C27} with $\partial x_n/\partial n_n=\pi^2/(k_nx_n)+(\ms/x_n)\partial\ms/\partial n_n$ gives Eq.~\eqref{eq:A00}.

\section{The expansion in $K$}\label{app:slow}

\subsection{Orders}

The configuration with $-K$ is the mirror image of that with $K$ under $z\to-z$. Scalars and time components ($\ms$, $\gw$, $\gr$, $\Lambda$, $\mean{T^{00}}$, $\mean{T^{xx}}$, $\mean{T^{zz}}$) are therefore even in $K$, and spatial components ($n^z$, $p^z$, $\phi_\omega$, $\phi_\rho$, $\mean{T^{0z}}$) are odd. Since $\cA|_0$ is the limit of a ratio of $K^2$ coefficients in Eq.~\eqref{eq:ABCT}, the currents and $\mean{T^{0z}}$ are needed to $O(K)$ and the anisotropy $\mean{T^{zz}}-\mean{T^{xx}}$ to $O(K^2)$ \cite{Comer:2002dm}. The $O(K^2)$ shifts of $\ms$, $\gw$ and $\gr$ change only the isotropic parts of the stress tensor and drop out.

\subsection{Currents at order $K$}

To first order Eq.~\eqref{eq:vel} gives $v_n=-V_n^z/x_n$ and $v_p=(K-V_p^z)/x_p$. With $\phi_\omega=g_\omega\omega^z$, $\phi_\rho=g_\rho\rho_3^z$, $\phi'\equiv\partial\phi/\partial K|_0$ and
\begin{equation}
s_n=\phi'_\omega-\tfrac12\phi'_\rho,\qquad s_p=\phi'_\omega+\tfrac12\phi'_\rho+1,\label{app:D33}
\end{equation}
the currents $n^z=n_nv_n$ and $p^z=n_pv_p$ are
\begin{equation}
n^z=\alpha_ns_nK\equiv n_1K,\quad p^z=\alpha_ps_pK\equiv p_1K,\quad \alpha_B=\frac{n_B}{x_B},\label{app:D37}
\end{equation}
Eqs.~(A5) and (A6) of \cite{Kheto:2013kfa} and (A6) and (A7) of \cite{Comer:2002dm}. There they were obtained by expanding the integrals over displaced spheres; here they follow from the frame conditions.

\subsection{Spatial meson fields at order $K$}

The $z$ components of Eqs.~\eqref{eq:omega} and \eqref{eq:rho} at $O(K)$, where $a_\omega$ and $a_\rho$ take their background values, give
\begin{equation}
p^z+n^z=-\frac{\phi'_\omega K}{\ctw},\qquad p^z-n^z=-\frac{2\phi'_\rho K}{\ctr},\label{app:D40}
\end{equation}
as in Eqs.~(A7) and (A8) of \cite{Kheto:2013kfa}. With Eq.~\eqref{app:D37} this is the linear system
\begin{align}
\big[1+\ctw(\alpha_n+\alpha_p)\big]\phi'_\omega+\tfrac12\ctw(\alpha_p-\alpha_n)\,\phi'_\rho&=-\ctw\,\alpha_p,\nonumber\\
\tfrac12\ctr(\alpha_p-\alpha_n)\,\phi'_\omega+\big[1+\tfrac14\ctr(\alpha_n+\alpha_p)\big]\phi'_\rho&=-\tfrac12\ctr\,\alpha_p ,\label{app:D41}
\end{align}
with the determinant
\begin{equation}
\mathcal D=1+(\ctw+\tfrac14\ctr)(\alpha_n+\alpha_p)+\ctw\ctr\,\alpha_n\alpha_p .\label{app:D42}
\end{equation}
Its solution,
\begin{equation}
\phi'_\omega=-\frac{\ctw\,\alpha_p\,(1+\tfrac12\ctr\alpha_n)}{\mathcal D},\quad
\phi'_\rho=-\frac{\ctr\,\alpha_p\,(1+2\ctw\alpha_n)}{2\mathcal D},\label{app:D43}
\end{equation}
is Eqs.~(A9) and (A10) of \cite{Kheto:2013kfa} with $c^2_\omega\to\ctw$ and $c^2_\rho\to\ctr$. In terms of $a\equiv\ctw-\tfrac14\ctr$ and $b\equiv\ctw+\tfrac14\ctr$, $\mathcal D=(1+b\alpha_n)(1+b\alpha_p)-a^2\alpha_n\alpha_p$ and the shifts are
\begin{equation}
s_n=-\frac{a\,\alpha_p}{\mathcal D},\qquad s_p=\frac{1+b\,\alpha_n}{\mathcal D}.\label{app:D46}
\end{equation}

\subsection{Order $K^2$}

By Eq.~\eqref{eq:Ttwo}, $\mean{T^{0z}}=n^0\mu_z+p^0\chi^N_z=n_pK$ for the nucleons, and $\mean{T^{zz}}-\mean{T^{xx}}=n^z\mu_z+p^z\chi^N_z=p_1K^2$ exactly. To first order $v_n=s_nK/x_n$ and $v_p=s_pK/x_p$, so $\Delta=Kd/(n_nn_p)$ with $d\equiv n_np_1-n_1n_p$, and
\begin{equation}
x^2-np=\tfrac12n_nn_p\Delta^2=\frac{K^2d^2}{2n_nn_p},\label{app:x2np}
\end{equation}
which is Eq.~\eqref{eq:x2np}. For any description of the seas the first-order quantities are the same: the currents~\eqref{app:D37}, the nucleon enthalpy $\mathcal E_0=\mu|_0n_n+\chi^N|_0n_p$ and the momentum density $n_pK$. Writing the anisotropy as $\mean{T^{zz}}-\mean{T^{xx}}=\Delta_2K^2$ and inserting these into Eq.~\eqref{eq:ABCT}, the factors $K^2$ cancel:
\begin{equation}
\cA|_0=-\frac{n_1p_1\,\mathcal E_0+n_nn_p\,\Delta_2-(n_np_1+n_1n_p)\,n_p}{d^2}.\label{app:E51}
\end{equation}
The static and spatial field equations carry the same screened couplings, which gives the identity $\mu|_0n_1+\chi^N|_0p_1=n_p$. With it the numerator becomes $\mu|_0n_1d+n_nn_p(\Delta_2-p_1)$, and
\begin{equation}
\cA|_0=\underbrace{-\frac{\mu|_0n_1}{d}}_{\rm (I)}+\underbrace{\frac{n_nn_p\,(p_1-\Delta_2)}{d^2}}_{\rm (II)}.\label{app:E55}
\end{equation}
From Eq.~\eqref{app:D46}, $d=\mu|_0\alpha_n\alpha_p/\mathcal D$, so term (I) is $\ctw-\tfrac14\ctr$; it needs only first-order information. Term (II) measures the departure of the anisotropy from its two-fluid value. For boosted seas $\Delta_2=p_1$ exactly, term (II) vanishes, and $\cA|_0=\ctw-\tfrac14\ctr$, Eq.~\eqref{eq:A0}.

\section{Crust--core join}\label{app:maxwell}
The compressible-liquid-drop crust is computed with the same parameter set and joined to the core by a Maxwell construction: at the transition pressure $P_M$ the Gibbs energy per baryon $g=(\varepsilon+P)/n_b$ is the same in both phases, and the density jumps from $n_1$ in the crust to $n_2$ in the core. Entrainment is evaluated for $n_b\ge n_2$. For the member $\Ls=0.005$ of the second family the two $g(P)$ curves do not cross in the relevant range, and the crust is joined where the energy densities cross, at $P=0.267\,{\rm MeV\,fm^{-3}}$.

\section{Symmetry-energy calibration}\label{app:beta}
The families use the approximate symmetry energy
\begin{equation}
E_{\rm sym}(n)=\frac{k_F^2}{6\sqrt{k_F^2+m_*^2}}+\frac18\,\ctr\,n,\qquad k_F=(\tfrac32\pi^2n)^{1/3},\label{app:I72}
\end{equation}
held fixed at $k_F=1.15\,\fmu^{-1}$ ($n_a\simeq0.103\,\fmu^{-3}$). For the $\Ls$ family $\ctr=\Cr/[1+2\Ls\Cr(\gs)_0^2]$ at the anchor, and keeping $\ctr$ at its base value $c^{2\,(0)}_\rho$ gives
\begin{equation}
\Cr(\Ls)=\frac{c^{2\,(0)}_\rho}{1-2\Ls\,c^{2\,(0)}_\rho\,(\gs)_0^2(n_a)}.\label{app:I73}
\end{equation}
The $\Lv$ family follows with $\Lv(\gw)_0^2$ in place of $\Ls(\gs)_0^2$. The third family uses the isoscalar couplings of FSU2H with $\zeta=0.008$ and $\Lv=0.01$ and varies $\Ls$. The calibration holds $(\gs)_0(n_a)$ at its base value and does not fix the symmetry energy at other densities.

\section{Displaced Fermi spheres}\label{app:disp}

This appendix gives the displaced-sphere calculation of \cite{Comer:2002dm} and \cite{Kheto:2013kfa}, generalised to the nonlinear couplings, in compact form. The sea integrals are their Eqs.~(48), (50) and Eqs.~(24)--(27), with the kinetic displacements $\sigma_n=\phi_\omega-\tfrac12\phi_\rho$ and $\sigma_p=K+\phi_\omega+\tfrac12\phi_\rho$.

\subsection{First order in $K$}
With $\sigma_B=s_BK$ the currents and the spatial fields at $O(K)$ are those of Appendix~\ref{app:slow}, Eqs.~\eqref{app:D37}--\eqref{app:D46}: in kinetic momentum the displaced spheres move with the same velocities as the boosted seas. The nucleon enthalpy $\mathcal E_0=\mu|_0n_n+\chi^N|_0n_p$ and the momentum density $\mean{T^{0z}}=n_pK$ are also the same in both descriptions.

\subsection{Anisotropy at second order}
Expanding the sea integrals to $O(\sigma^2)$ and averaging over directions gives the sea part of the anisotropy,
\begin{equation}
\begin{gathered}\mathcal K^{zz}_B-\mathcal K^{xx}_B=J_B\,\sigma_B^2,\qquad J_B=\frac{k_B^3(4k_B^2+5m_*^2)}{15\pi^2x_B^3},\\ \alpha_B-J_B=\frac{k_B^5}{15\pi^2x_B^3},\end{gathered}\label{app:D38}
\end{equation}
with $\mathcal K^{\mu\nu}_B=\mean{\bar\psi_B\gamma^\mu\pi^\nu\psi_B}$. Adding the field part, $\phi_\omega^2/\ctw+\phi_\rho^2/\ctr$, and using the first-order field equations, the anisotropy $\mean{T^{zz}}-\mean{T^{xx}}=\Delta_2K^2$ is
\begin{equation}
\Delta_2=\sum_BJ_Bs_B^2+\frac{\phi'^2_\omega}{\ctw}+\frac{\phi'^2_\rho}{\ctr}=p_1-\sum_B(\alpha_B-J_B)s_B^2 ,\label{app:D50}
\end{equation}
which is Eq.~\eqref{eq:aniso}. The two-fluid value is $\Delta_2=p_1$.

\subsection{Closed form of $\cA|_0$}\label{app:slowA0}
For displaced spheres Eqs.~\eqref{app:E51} and \eqref{app:E55} hold with $\Delta_2$ from Eq.~\eqref{app:D50}, so $p_1-\Delta_2=\sum_B(\alpha_B-J_B)s_B^2\neq0$. Term (I) is $a=\ctw-\tfrac14\ctr$, as for boosted seas. Inserting $s_B$ from Eq.~\eqref{app:D46} in term (II), the factors $\mathcal D^2$ cancel:
\begin{align}
\cA|_0=\;&a+\frac{3\pi^2k_p^2x_n^2}{5\mu^2|_0k_n^3x_p}+\frac{2b}{5\mu^2|_0}\,\frac{k_p^2x_n}{x_p}\nonumber\\
&+\frac{1}{15\pi^2\mu^2|_0}\Big(a^2\,\frac{k_n^2k_p^3}{x_n}+b^2\,\frac{k_p^2k_n^3}{x_p}\Big).\label{app:E64}
\end{align}
For $\zeta=\Lv=\Ls=0$ this is Eq.~(32) of \cite{Kheto:2013kfa}, and for $c_\rho=0$ Eq.~(63) of \cite{Comer:2002dm}. The second term survives at $\ctw=\ctr=0$; it is the free-gas entry of Table~\ref{tab:routes}. The coefficients $\cB|_0$ and $\cC|_0$ follow from the second forms of Eq.~\eqref{eq:B0C0} and generalise Eqs.~(33) and (34) of \cite{Kheto:2013kfa}.

\subsection{The three routes}\label{app:routes}

Route (b) is Eq.~\eqref{app:E55}. Route (a) uses $\cB=(\mu|_0-\cA p)/n$ in the spatial part of $\mu_\nu=\cB n_\nu+\cA p_\nu$: $0=\mu_z=(\mu|_0n_1+\cA\,d)/n$, so $\cA=-\mu|_0n_1/d$, which is term (I). Route (c) differentiates $\Lambda$ at fixed $n^2$ and $p^2$. For displaced spheres $k_B$ fixes $n^0$ and $p^0$, so the rest densities change at $O(K^2)$; correcting for this gives $\cA=[\mu|_0n_1^2/n+\chi|_0p_1^2/p-2\Lambda_2]\,n_nn_p/d^2$, with $\Lambda_2$ the $K^2$ coefficient of $\Lambda$. The anisotropy enters $\Lambda_2$ once more through $\mean{T^z{}_z}$, and route (c) gives (I)$+2\,$(II).

\section{From displaced to boosted seas}\label{app:disp2boost}

The result of Appendix~\ref{app:disp} turns into Eq.~\eqref{eq:A0} when the displaced sphere is replaced by the boosted sea. Only the deformation at second order in $K$ needs to be added.

\textit{Fermi surface.} Write the Fermi surface in polar coordinates about the origin of kinetic-momentum space as $k_F(\theta)=k_B+\delta_1+\delta_2$. For the displaced sphere, $|\bm\pi-\sigma_B\hat z|=k_B$ gives
\begin{equation}
\delta_1=\sigma_B\cos\theta,\qquad \delta_2^{\rm disp}=-\frac{\sigma_B^2}{2k_B}\sin^2\theta .\label{app:kdisp}
\end{equation}
For the boosted sea the surface is $E_\pi-v_B\pi_z=x_B/\gamma_B$, by Eq.~\eqref{eq:fmin}. With $E_\pi=x_B+(k_B/x_B)\delta+(m_*^2/2x_B^3)\delta^2$ at $|\bm\pi|=k_B+\delta$ and $\sigma_B=x_Bv_B$, the first order again gives $\delta_1=\sigma_B\cos\theta$, and the second order gives
\begin{equation}
\delta_2^{\rm boost}=\frac{\sigma_B^2}{2k_B}\Big[\cos^2\theta\Big(1+\frac{k_B^2}{x_B^2}\Big)-1\Big]=\delta_2^{\rm disp}+\frac{k_B\sigma_B^2}{2x_B^2}\cos^2\theta,\label{app:kboost}
\end{equation}
which is Eq.~\eqref{eq:stretch}. Because the surfaces agree at first order, the currents, the momentum density and the spatial fields at $O(K)$ coincide. The difference is a stretching along $z$, even in $\cos\theta$, which vanishes in the non-relativistic limit $k_B\ll x_B$.

\textit{Density.} The extra shell $\delta k=k_B\sigma_B^2\cos^2\theta/2x_B^2$ holds $(k_B^2/\pi^2)\mean{\delta k}=k_B^3\sigma_B^2/(6\pi^2x_B^2)=\tfrac12n_Bv_B^2$ particles per unit volume, where $\mean{\cdots}$ is the average over directions. This is $(\gamma_B-1)n_B$, the increase in the lab-frame density of a fluid of rest density $n_B$: the stretching restores the rest density that the displaced sphere loses. Route (c) therefore needs no density correction for boosted seas.

\textit{Anisotropy.} The extra shell adds to $\mathcal K^{zz}_B-\mathcal K^{xx}_B$
\begin{equation}
\begin{split}&\frac{k_B^4}{\pi^2x_B}\,\mean{\big(\cos^2\theta-\tfrac12\sin^2\theta\big)\,\delta k}\\&\qquad=\frac{k_B^5\sigma_B^2}{2\pi^2x_B^3}\Big(\frac15-\frac1{15}\Big)=\frac{k_B^5\,\sigma_B^2}{15\pi^2x_B^3},\end{split}\label{app:extra}
\end{equation}
using $\mean{\cos^4\theta}=\tfrac15$ and $\mean{\cos^2\theta\sin^2\theta}=\tfrac2{15}$. This is $(\alpha_B-J_B)\sigma_B^2$ of Eq.~\eqref{app:D38}. For the boosted sea, therefore, $J_B\to\alpha_B$, and the sea part of the anisotropy becomes $\alpha_B\sigma_B^2=x_Bn_Bv_B^2$, the momentum flux of a moving perfect fluid.

\textit{Coefficients.} With $J_B\to\alpha_B$, Eq.~\eqref{app:D50} gives $\Delta_2=p_1$, term (II) of Eq.~\eqref{app:E55} vanishes, and $\cA|_0=\ctw-\tfrac14\ctr$. In Eq.~\eqref{app:E64} this deletes every term with the factor $\mu^{-2}|_0$, and Eq.~\eqref{eq:B0C0} follows. Routes (a) and (b) coincide because every component of $\mu_\nu=\cB n_\nu+\cA p_\nu$ holds, and route (c) agrees because the rest densities are fixed. Term (II) is thus the part of the momentum flux that a rigidly displaced sphere fails to carry. It is a relativistic kinematic effect of relative size $k_B^2/x_B^2$, unrelated to the interaction between the fluids.

\bibliography{master_inspire_updated}

@article{Allard:2020gvh,
    author = "Allard, Valentin and Chamel, Nicolas",
    title = "{Entrainment effects in neutron-proton mixtures within the nuclear-energy density functional theory. II. Finite temperatures and arbitrary currents}",
    eprint = "2006.15317",
    archivePrefix = "arXiv",
    primaryClass = "nucl-th",
    doi = "10.1103/PhysRevC.103.025804",
    journal = "Phys. Rev. C",
    volume = "103",
    number = "2",
    pages = "025804",
    year = "2021"
}

@article{Anderson:1975zze,
    author = "Anderson, P. W. and Itoh, N.",
    title = "{Pulsar glitches and restlessness as a hard superfluidity phenomenon}",
    journal = "Nature",
    volume = "256",
    pages = "25--27",
    year = "1975",
    doi = "10.1038/256025a0"
}

@article{Andersson:2000hy,
    author = "Andersson, N. and Comer, G. L.",
    title = "{Slowly rotating general relativistic superfluid neutron stars}",
    journal = "Class. Quant. Grav.",
    volume = "18",
    pages = "969--1002",
    year = "2001",
    eprint = "gr-qc/0009089",
    archivePrefix = "arXiv",
    doi = "10.1088/0264-9381/18/6/302"
}

@article{Andersson:2002jd,
    author = "Andersson, N. and Comer, G. L. and Langlois, D.",
    title = "{Oscillations of general relativistic superfluid neutron stars}",
    journal = "Phys. Rev. D",
    volume = "66",
    pages = "104002",
    year = "2002",
    eprint = "gr-qc/0203039",
    archivePrefix = "arXiv",
    doi = "10.1103/PhysRevD.66.104002"
}

@article{Andersson:2006nr,
    author = "Andersson, N. and Comer, G. L.",
    title = "{Relativistic fluid dynamics: Physics for many different scales}",
    journal = "Living Rev. Rel.",
    volume = "10",
    pages = "1",
    year = "2007",
    eprint = "gr-qc/0605010",
    archivePrefix = "arXiv",
    doi = "10.12942/lrr-2007-1"
}

@article{Andersson:2012iu,
    author = "Andersson, N. and Glampedakis, K. and Ho, W. C. G. and Espinoza, C. M.",
    title = "{Pulsar glitches: The crust is not enough}",
    journal = "Phys. Rev. Lett.",
    volume = "109",
    pages = "241103",
    year = "2012",
    eprint = "1207.0633",
    archivePrefix = "arXiv",
    primaryClass = "astro-ph.SR",
    doi = "10.1103/PhysRevLett.109.241103"
}

@article{Andersson:2020phh,
    author = "Andersson, Nils and Comer, Gregory L.",
    title = "{Relativistic fluid dynamics: physics for many different scales}",
    eprint = "2008.12069",
    archivePrefix = "arXiv",
    primaryClass = "gr-qc",
    doi = "10.1007/s41114-021-00031-6",
    journal = "Living Rev. Rel.",
    volume = "24",
    number = "1",
    pages = "3",
    year = "2021"
}

@article{Andreev:1976,
    author = "Andreev, A. F. and Bashkin, E. P.",
    title = "{Three-velocity hydrodynamics of superfluid solutions}",
    journal = "Sov. Phys. JETP",
    volume = "42",
    pages = "164",
    year = "1976"
}

@article{Antoniadis:2013pzd,
    author = "Antoniadis, John and others",
    title = "{A Massive Pulsar in a Compact Relativistic Binary}",
    journal = "Science",
    volume = "340",
    pages = "6131",
    year = "2013",
    eprint = "1304.6875",
    archivePrefix = "arXiv",
    primaryClass = "astro-ph.HE",
    doi = "10.1126/science.1233232"
}

@article{Aranguren:2022ted,
    author = {Aranguren, Eneko and Font, Jos{\'e} A. and Sanchis-Gual, Nicolas and Vera, Ra{\"u}l},
    title = "{Revised formalism for slowly rotating superfluid neutron stars in general relativity}",
    eprint = "2212.02390",
    archivePrefix = "arXiv",
    primaryClass = "gr-qc",
    doi = "10.1103/PhysRevD.107.044034",
    journal = "Phys. Rev. D",
    volume = "107",
    number = "4",
    pages = "044034",
    year = "2023"
}

@article{Aranguren:2023ujo,
    author = {Aranguren, Eneko and Font, Jos{\'e} A. and Sanchis-Gual, Nicolas and Vera, Ra{\"u}l},
    title = "{Revisiting the I-Love-Q relations for superfluid neutron stars}",
    eprint = "2309.03816",
    archivePrefix = "arXiv",
    primaryClass = "gr-qc",
    doi = "10.1103/PhysRevD.108.104065",
    journal = "Phys. Rev. D",
    volume = "108",
    number = "10",
    pages = "104065",
    year = "2023"
}

@article{Baym:1969fiw,
    author = "Baym, Gordon and Pethick, Christopher and Pines, David",
    title = "{Superfluidity in Neutron Stars}",
    doi = "10.1038/224673a0",
    journal = "Nature",
    volume = "224",
    number = "5220",
    pages = "673--674",
    year = "1969"
}

@article{Boguta:1977xi,
    author = "Boguta, J. and Bodmer, A. R.",
    title = "{Relativistic Calculation of Nuclear Matter and the Nuclear Surface}",
    journal = "Nucl. Phys. A",
    volume = "292",
    pages = "413--428",
    year = "1977",
    doi = "10.1016/0375-9474(77)90626-1"
}

@article{Borumand:1996zz,
    author = "Borumand, M. and Joynt, R. and Kluzniak, W.",
    title = "{Superfluid densities in neutron-star matter}",
    journal = "Phys. Rev. C",
    volume = "54",
    pages = "2745--2750",
    year = "1996",
    doi = "10.1103/PhysRevC.54.2745"
}

@article{Carlier:2026qfy,
    author = "Carlier, Ethan and Chamel, Nicolas",
    title = "{Tidal deformations of general-relativistic multifluid compact stars}",
    eprint = "2603.29726",
    archivePrefix = "arXiv",
    primaryClass = "gr-qc",
    doi = "10.1007/s10714-026-03582-7",
    journal = "Gen. Rel. Grav.",
    volume = "58",
    number = "7",
    pages = "78",
    year = "2026"
}

@article{Carter:1987qr,
    author = "Carter, Brandon",
    title = "{Covariant Theory of Conductivity in Ideal Fluid or Solid Media}",
    reportNumber = "NSF-ITP-87-97",
    journal = "Lect. Notes Math.",
    volume = "1385",
    pages = "1--64",
    year = "1989"
}

@article{Carter:1995if,
    author = "Carter, Brandon and Langlois, David",
    title = "{The Equation of state for cool relativistic two constituent superfluid dynamics}",
    journal = "Phys. Rev. D",
    volume = "51",
    pages = "5855--5864",
    year = "1995",
    eprint = "hep-th/9507058",
    archivePrefix = "arXiv",
    doi = "10.1103/PhysRevD.51.5855"
}

@article{Carter:1998rn,
    author = "Carter, Brandon and Langlois, David",
    title = "{Relativistic models for superconducting superfluid mixtures}",
    journal = "Nucl. Phys. B",
    volume = "531",
    pages = "478--504",
    year = "1998",
    eprint = "gr-qc/9806024",
    archivePrefix = "arXiv",
    doi = "10.1016/S0550-3213(98)00430-1"
}

@article{Chamel:2006rc,
    author = "Chamel, Nicolas and Haensel, Pawel",
    title = "{Entrainment parameters in cold superfluid neutron star core}",
    journal = "Phys. Rev. C",
    volume = "73",
    pages = "045802",
    year = "2006",
    eprint = "nucl-th/0603018",
    archivePrefix = "arXiv",
    doi = "10.1103/PhysRevC.73.045802"
}

@article{Chamel:2008ut,
    author = "Chamel, N.",
    title = "{Two-fluid models of superfluid neutron star cores}",
    journal = "Mon. Not. Roy. Astron. Soc.",
    volume = "388",
    pages = "737",
    year = "2008",
    eprint = "0805.1007",
    archivePrefix = "arXiv",
    primaryClass = "astro-ph",
    doi = "10.1111/j.1365-2966.2008.13426.x"
}

@article{Chamel:2012ae,
    author = "Chamel, N.",
    title = "{Crustal Entrainment and Pulsar Glitches}",
    journal = "Phys. Rev. Lett.",
    volume = "110",
    number = "1",
    pages = "011101",
    year = "2013",
    eprint = "1210.8177",
    archivePrefix = "arXiv",
    primaryClass = "astro-ph.HE",
    reportNumber = "INT-PUB-13-003",
    doi = "10.1103/PhysRevLett.110.011101"
}

@article{Chamel:2019uxa,
    author = "Chamel, N. and Allard, V.",
    title = "{Entrainment effects in neutron-proton mixtures within the nuclear energy-density functional theory: Low-temperature limit}",
    eprint = "2102.02474",
    archivePrefix = "arXiv",
    primaryClass = "nucl-th",
    doi = "10.1103/PhysRevC.100.065801",
    journal = "Phys. Rev. C",
    volume = "100",
    number = "6",
    pages = "065801",
    year = "2019"
}

@article{Char:2018grw,
    author = "Char, Prasanta and Datta, Sayak",
    title = "{Relativistic tidal properties of superfluid neutron stars}",
    eprint = "1806.10986",
    archivePrefix = "arXiv",
    primaryClass = "gr-qc",
    doi = "10.1103/PhysRevD.98.084010",
    journal = "Phys. Rev. D",
    volume = "98",
    number = "8",
    pages = "084010",
    year = "2018"
}

@article{Comer:1994tw,
    author = "Comer, G. L. and Langlois, D.",
    title = "{Hamiltonian formulation for relativistic superfluids}",
    journal = "Class. Quant. Grav.",
    volume = "11",
    pages = "709--721",
    year = "1994",
    doi = "10.1088/0264-9381/11/3/021"
}

@article{Comer:1999rs,
    author = "Comer, G. L. and Langlois, David and Lin, Lap Ming",
    title = "{Quasinormal modes of general relativistic superfluid neutron stars}",
    journal = "Phys. Rev. D",
    volume = "60",
    pages = "104025",
    year = "1999",
    eprint = "gr-qc/9908040",
    archivePrefix = "arXiv",
    doi = "10.1103/PhysRevD.60.104025"
}

@article{Comer:2002dm,
    author = "Comer, G. L. and Joynt, R.",
    title = "{A Relativistic mean field model for entrainment in general relativistic superfluid neutron stars}",
    journal = "Phys. Rev. D",
    volume = "68",
    pages = "023002",
    year = "2003",
    eprint = "gr-qc/0212083",
    archivePrefix = "arXiv",
    doi = "10.1103/PhysRevD.68.023002"
}

@article{Comer:2004yj,
    author = "Comer, G. L.",
    title = "{Slowly rotating general relativistic superfluid neutron stars with relativistic entrainment}",
    journal = "Phys. Rev. D",
    volume = "69",
    pages = "123009",
    year = "2004",
    eprint = "gr-qc/0402015",
    archivePrefix = "arXiv",
    doi = "10.1103/PhysRevD.69.123009"
}

@article{CREX:2022kgg,
    author = "Adhikari, D. and others",
    collaboration = "CREX",
    title = "{Precision Determination of the Neutral Weak Form Factor of Ca48}",
    journal = "Phys. Rev. Lett.",
    volume = "129",
    number = "4",
    pages = "042501",
    year = "2022",
    eprint = "2205.11593",
    archivePrefix = "arXiv",
    primaryClass = "nucl-ex",
    doi = "10.1103/PhysRevLett.129.042501"
}

@article{Datta:2019ueq,
    author = "Datta, Sayak and Char, Prasanta",
    title = "{Effect of superfluid matter of neutron star on the tidal deformability}",
    eprint = "1908.04235",
    archivePrefix = "arXiv",
    primaryClass = "gr-qc",
    doi = "10.1103/PhysRevD.101.064016",
    journal = "Phys. Rev. D",
    volume = "101",
    number = "6",
    pages = "064016",
    year = "2020"
}

@article{Dean:2002zx,
    author = "Dean, D. J. and Hjorth-Jensen, M.",
    title = "{Pairing in nuclear systems: From neutron stars to finite nuclei}",
    eprint = "nucl-th/0210033",
    archivePrefix = "arXiv",
    doi = "10.1103/RevModPhys.75.607",
    journal = "Rev. Mod. Phys.",
    volume = "75",
    pages = "607--656",
    year = "2003"
}

@article{Fattoyev:2010mx,
    author = "Fattoyev, F. J. and Horowitz, C. J. and Piekarewicz, J. and Shen, G.",
    title = "{Relativistic effective interaction for nuclei, giant resonances, and neutron stars}",
    journal = "Phys. Rev. C",
    volume = "82",
    pages = "055803",
    year = "2010",
    eprint = "1008.3030",
    archivePrefix = "arXiv",
    primaryClass = "nucl-th",
    doi = "10.1103/PhysRevC.82.055803"
}

@article{Fattoyev:2020cws,
    author = "Fattoyev, F. J. and Horowitz, C. J. and Piekarewicz, J. and Reed, Brendan",
    title = "{GW190814: Impact of a 2.6 solar mass neutron star on the nucleonic equations of state}",
    journal = "Phys. Rev. C",
    volume = "102",
    number = "6",
    pages = "065805",
    year = "2020",
    eprint = "2007.03799",
    archivePrefix = "arXiv",
    primaryClass = "nucl-th",
    doi = "10.1103/PhysRevC.102.065805"
}

@article{Fonseca:2021wxt,
    author = "Fonseca, E. and others",
    title = "{Refined Mass and Geometric Measurements of the High-mass PSR J0740+6620}",
    journal = "Astrophys. J. Lett.",
    volume = "915",
    number = "1",
    pages = "L12",
    year = "2021",
    eprint = "2104.00880",
    archivePrefix = "arXiv",
    primaryClass = "astro-ph.HE",
    doi = "10.3847/2041-8213/ac03b8"
}

@article{Glendenning:1984jr,
    author = "Glendenning, N. K.",
    title = "{Neutron Stars Are Giant Hypernuclei?}",
    journal = "Astrophys. J.",
    volume = "293",
    pages = "470--493",
    year = "1985",
    doi = "10.1086/163253"
}

@article{Gnedin:2000me,
    author = "Gnedin, Oleg Y. and Yakovlev, Dmitry G. and Potekhin, Alexander Y.",
    title = "{Thermal relaxation in young neutron stars}",
    eprint = "astro-ph/0012306",
    archivePrefix = "arXiv",
    doi = "10.1046/j.1365-8711.2001.04359.x",
    journal = "Mon. Not. Roy. Astron. Soc.",
    volume = "324",
    pages = "725",
    year = "2001"
}

@article{Gusakov:2005jx,
    author = "Gusakov, Michael E. and Haensel, P.",
    title = "{The Entrainment matrix of a superfluid neutron-proton mixture at a finite temperature}",
    journal = "Nucl. Phys. A",
    volume = "761",
    pages = "333--348",
    year = "2005",
    eprint = "astro-ph/0508104",
    archivePrefix = "arXiv",
    doi = "10.1016/J.NUCLPHYSA.2005.07.005"
}

@article{Gusakov:2009kc,
    author = "Gusakov, Mikhail E. and Kantor, Elena M. and Haensel, Pawel",
    title = "{The relativistic entrainment matrix of a superfluid nucleon-hyperon mixture at zero temperature}",
    eprint = "0904.3467",
    archivePrefix = "arXiv",
    primaryClass = "astro-ph.HE",
    doi = "10.1103/PhysRevC.79.055806",
    journal = "Phys. Rev. C",
    volume = "79",
    pages = "055806",
    year = "2009"
}

@article{Haskell:2017lkl,
    author = "Haskell, Brynmor and Sedrakian, Armen",
    title = "{Superfluidity and Superconductivity in Neutron Stars}",
    eprint = "1709.10340",
    archivePrefix = "arXiv",
    primaryClass = "astro-ph.HE",
    doi = "10.1007/978-3-319-97616-7_8",
    journal = "Astrophys. Space Sci. Libr.",
    volume = "457",
    pages = "401--454",
    year = "2018"
}

@article{Horowitz:2000xj,
    author = "Horowitz, C. J. and Piekarewicz, J.",
    title = "{Neutron star structure and the neutron radius of Pb-208}",
    eprint = "astro-ph/0010227",
    archivePrefix = "arXiv",
    doi = "10.1103/PhysRevLett.86.5647",
    journal = "Phys. Rev. Lett.",
    volume = "86",
    pages = "5647",
    year = "2001"
}

@article{Kheto:2013kfa,
    author = "Kheto, Apurba and Bandyopadhyay, Debades",
    title = "{Isospin dependence of entrainment in superfluid neutron stars in a relativistic model}",
    journal = "Phys. Rev. D",
    volume = "89",
    number = "2",
    pages = "023007",
    year = "2014",
    eprint = "1308.5567",
    archivePrefix = "arXiv",
    primaryClass = "astro-ph.HE",
    doi = "10.1103/PhysRevD.89.023007"
}

@article{Kheto:2015gha,
    author = "Kheto, Apurba and Bandyopadhyay, Debades",
    title = "{Slowly rotating superfluid neutron stars with isospin dependent entrainment in a two-fluid model}",
    journal = "Phys. Rev. D",
    volume = "91",
    number = "4",
    pages = "043006",
    year = "2015",
    eprint = "1502.03920",
    archivePrefix = "arXiv",
    primaryClass = "astro-ph.HE",
    doi = "10.1103/PhysRevD.91.043006"
}

@article{Lalazissis:1996rd,
    author = "Lalazissis, G. A. and Konig, J. and Ring, P.",
    title = "{A New parametrization for the Lagrangian density of relativistic mean field theory}",
    journal = "Phys. Rev. C",
    volume = "55",
    pages = "540--543",
    year = "1997",
    eprint = "nucl-th/9607039",
    archivePrefix = "arXiv",
    doi = "10.1103/PhysRevC.55.540"
}

@article{Langlois:1997bz,
    author = "Langlois, David and Sedrakian, David M. and Carter, Brandon",
    title = "{Differential rotation of relativistic superfluid in neutron stars}",
    journal = "Mon. Not. Roy. Astron. Soc.",
    volume = "297",
    pages = "1189",
    year = "1998",
    eprint = "astro-ph/9711042",
    archivePrefix = "arXiv",
    doi = "10.1046/j.1365-8711.1998.01575.x"
}

@article{Lin:2007dg,
    author = "Lin, Lap-Ming and Andersson, N. and Comer, G. L.",
    title = "{Oscillations of general relativistic multi-fluid / multi-layer compact stars}",
    eprint = "0709.0660",
    archivePrefix = "arXiv",
    primaryClass = "gr-qc",
    doi = "10.1103/PhysRevD.78.083008",
    journal = "Phys. Rev. D",
    volume = "78",
    pages = "083008",
    year = "2008"
}

@article{Migdal:1959noc,
    author = "Migdal, A. B.",
    title = "{Superfluidity and the moments of inertia of nuclei}",
    journal = "Nucl. Phys.",
    volume = "13",
    number = "5",
    pages = "655--674",
    year = "1959",
    doi = "10.1016/0029-5582(59)90264-0"
}

@article{Miller:2019cac,
    author = "Miller, M. C. and others",
    title = "{PSR J0030+0451 Mass and Radius from NICER Data and Implications for the Properties of Neutron Star Matter}",
    journal = "Astrophys. J. Lett.",
    volume = "887",
    pages = "L24",
    year = "2019",
    eprint = "1912.05705",
    archivePrefix = "arXiv",
    primaryClass = "astro-ph.HE",
    doi = "10.3847/2041-8213/ab50c5"
}

@article{Miller:2021qha,
    author = "Miller, M. C. and others",
    title = "{The Radius of PSR J0740+6620 from NICER and XMM-Newton Data}",
    journal = "Astrophys. J. Lett.",
    volume = "918",
    number = "2",
    pages = "L28",
    year = "2021",
    eprint = "2105.06979",
    archivePrefix = "arXiv",
    primaryClass = "astro-ph.HE",
    doi = "10.3847/2041-8213/ac089b"
}

@article{Mueller:1996pm,
    author = "Mueller, Horst and Serot, Brian D.",
    title = "{Relativistic mean field theory and the high density nuclear equation of state}",
    eprint = "nucl-th/9603037",
    archivePrefix = "arXiv",
    reportNumber = "IU-NTC-96-03",
    doi = "10.1016/0375-9474(96)00187-X",
    journal = "Nucl. Phys. A",
    volume = "606",
    pages = "508--537",
    year = "1996"
}

@article{NANOGrav:2019jur,
    author = "Cromartie, H. T. and others",
    collaboration = "NANOGrav",
    title = "{Relativistic Shapiro delay measurements of an extremely massive millisecond pulsar}",
    journal = "Nature Astron.",
    volume = "4",
    number = "1",
    pages = "72--76",
    year = "2019",
    eprint = "1904.06759",
    archivePrefix = "arXiv",
    primaryClass = "astro-ph.HE",
    doi = "10.1038/s41550-019-0880-2"
}

@article{Page:2010aw,
    author = "Page, Dany and Prakash, Madappa and Lattimer, James M. and Steiner, Andrew W.",
    title = "{Rapid Cooling of the Neutron Star in Cassiopeia A Triggered by Neutron Superfluidity in Dense Matter}",
    journal = "Phys. Rev. Lett.",
    volume = "106",
    pages = "081101",
    year = "2011",
    eprint = "1011.6142",
    archivePrefix = "arXiv",
    primaryClass = "astro-ph.HE",
    doi = "10.1103/PhysRevLett.106.081101"
}

@article{PREX:2021umo,
    author = "Adhikari, D. and others",
    collaboration = "PREX",
    title = "{Accurate Determination of the Neutron Skin Thickness of $^{208}$Pb through Parity-Violation in Electron Scattering}",
    eprint = "2102.10767",
    archivePrefix = "arXiv",
    primaryClass = "nucl-ex",
    reportNumber = "JLAB-PHY-21-3420",
    doi = "10.1103/PhysRevLett.126.172502",
    journal = "Phys. Rev. Lett.",
    volume = "126",
    number = "17",
    pages = "172502",
    year = "2021"
}

@article{Prix:2001xc,
    author = "Prix, R. and Comer, G. L. and Andersson, N.",
    title = "{Slowly rotating superfluid Newtonian neutron star model with entrainment}",
    journal = "Astron. Astrophys.",
    volume = "381",
    pages = "178--196",
    year = "2002",
    eprint = "astro-ph/0107176",
    archivePrefix = "arXiv",
    doi = "10.1051/0004-6361:20011499"
}

@article{Reed:2021nqk,
    author = "Reed, Brendan T. and Fattoyev, F. J. and Horowitz, C. J. and Piekarewicz, J.",
    title = "{Implications of PREX-2 on the Equation of State of Neutron-Rich Matter}",
    journal = "Phys. Rev. Lett.",
    volume = "126",
    number = "17",
    pages = "172503",
    year = "2021",
    eprint = "2101.03193",
    archivePrefix = "arXiv",
    primaryClass = "nucl-th",
    doi = "10.1103/PhysRevLett.126.172503"
}

@article{Riley:2019yda,
    author = "Riley, Thomas E. and others",
    title = "{A NICER View of PSR J0030+0451: Millisecond Pulsar Parameter Estimation}",
    journal = "Astrophys. J. Lett.",
    volume = "887",
    pages = "L21",
    year = "2019",
    eprint = "1912.05702",
    archivePrefix = "arXiv",
    primaryClass = "astro-ph.HE",
    doi = "10.3847/2041-8213/ab481c"
}

@article{Riley:2021pdl,
    author = "Riley, Thomas E. and others",
    title = "{A NICER View of the Massive Pulsar PSR J0740+6620 Informed by Radio Timing and XMM-Newton Spectroscopy}",
    journal = "Astrophys. J. Lett.",
    volume = "918",
    number = "2",
    pages = "L27",
    year = "2021",
    eprint = "2105.06980",
    archivePrefix = "arXiv",
    primaryClass = "astro-ph.HE",
    doi = "10.3847/2041-8213/ac0a81"
}

@article{Serot:1984ey,
    author = "Serot, Brian D. and Walecka, John Dirk",
    title = "{The Relativistic Nuclear Many Body Problem}",
    journal = "Adv. Nucl. Phys.",
    volume = "16",
    pages = "1-327",
    year = "1986",
    reportNumber = "ITP-740-STANFORD"
}

@article{Shternin:2010qi,
    author = "Shternin, Peter S. and Yakovlev, Dmitry G. and Heinke, Craig O. and Ho, Wynn C. G. and Patnaude, Daniel J.",
    title = "{Cooling neutron star in the Cassiopeia{\textasciitilde}A supernova remnant: Evidence for superfluidity in the core}",
    journal = "Mon. Not. Roy. Astron. Soc.",
    volume = "412",
    pages = "L108--L112",
    year = "2011",
    eprint = "1012.0045",
    archivePrefix = "arXiv",
    primaryClass = "astro-ph.SR",
    doi = "10.1111/j.1745-3933.2011.01015.x"
}

@article{Sourie:2016hrk,
    author = "Sourie, Aur{\'e}lien and Oertel, Micaela and Novak, J{\'e}r{\^o}me",
    title = "{Numerical models for stationary superfluid neutron stars in general relativity with realistic equations of state}",
    eprint = "1602.06228",
    archivePrefix = "arXiv",
    primaryClass = "astro-ph.HE",
    doi = "10.1103/PhysRevD.93.083004",
    journal = "Phys. Rev. D",
    volume = "93",
    number = "8",
    pages = "083004",
    year = "2016"
}

@article{Sun:2023xkg,
    author = "Sun, Boyang and Bhattiprolu, Saketh and Lattimer, James M.",
    title = "{Compiled properties of nucleonic matter and nuclear and neutron star models from nonrelativistic and relativistic interactions}",
    eprint = "2311.00843",
    archivePrefix = "arXiv",
    primaryClass = "nucl-th",
    doi = "10.1103/PhysRevC.109.055801",
    journal = "Phys. Rev. C",
    volume = "109",
    number = "5",
    pages = "055801",
    year = "2024"
}

@article{Tolos:2016hhl,
    author = "Tolos, Laura and Centelles, Mario and Ramos, Angels",
    title = "{Equation of State for Nucleonic and Hyperonic Neutron Stars with Mass and Radius Constraints}",
    eprint = "1610.00919",
    archivePrefix = "arXiv",
    primaryClass = "astro-ph.HE",
    doi = "10.3847/1538-4357/834/1/3",
    journal = "Astrophys. J.",
    volume = "834",
    number = "1",
    pages = "3",
    year = "2017"
}

@article{Tolos:2017lgv,
    author = "Tolos, Laura and Centelles, Mario and Ramos, Angels",
    title = "{The Equation of State for the Nucleonic and Hyperonic Core of Neutron Stars}",
    eprint = "1708.08681",
    archivePrefix = "arXiv",
    primaryClass = "astro-ph.HE",
    doi = "10.1017/pasa.2017.60",
    journal = "Publ. Astron. Soc. Austral.",
    volume = "34",
    pages = "e065",
    month = "8",
    year = "2017"
}

@article{Yeung:2021wvt,
    author = "Yeung, Cheung-Hei and Lin, Lap-Ming and Andersson, Nils and Comer, Greg",
    title = "{The I-Love-Q Relations for Superfluid Neutron Stars}",
    eprint = "2105.00798",
    archivePrefix = "arXiv",
    primaryClass = "astro-ph.HE",
    doi = "10.3390/universe7040111",
    journal = "Universe",
    volume = "7",
    number = "4",
    pages = "111",
    year = "2021"
}
\end{document}